\documentclass[aps,pre,onecolumn,superscriptaddress,longbibliography,nofootinbib]{revtex4-2}

\usepackage[T1]{fontenc}
\usepackage{lmodern}
\usepackage{amsmath,amssymb}
\usepackage{graphicx}
\usepackage[colorlinks=true,linkcolor=blue,citecolor=blue,urlcolor=blue]{hyperref}

\newcommand{\Wi}{\mathrm{Wi}}
\newcommand{\kB}{k_{B}}
\newcommand{\avg}[1]{\langle #1\rangle}
\newcommand{\dd}{\mathrm{d}}
\newcommand{\DLJ}{D_{\mathrm{LJ}}}

\begin{document}

\title{Diffusion via the Boltzmann-BGK Moment Hierarchy}


\author{Nima Iranmanesh}
\affiliation{Department of Mechanical Engineering, Stony Brook University, Stony Brook, NY 11794, USA}
\author{Carlos E. Colosqui}
\email[Corresponding Author:]{carlos.colosqui@stonybrook.edu}
\affiliation{Department of Mechanical Engineering, Stony Brook University, Stony Brook, NY 11794, USA}
\affiliation{Department of Applied Mathematics \& Statistics, Stony Brook University, Stony Brook, NY 11794, USA}


\begin{abstract}
This work proposes a theoretical and computational framework to describe diffusion beyond Fick's law, by integrating momentum relaxation and fine-scale metastability, based on successive truncations of the Hermite moment hierarchy of the Bhatnagar--Gross--Krook (BGK) equation. 
Considering diffusion in free space and harmonic wells, with and 
without fine-scale energy barriers, low-order truncations of the BGK moment 
hierarchy recover classical non-Fickian diffusion models, including the Ornstein--F\"urth and Maxwell--Cattaneo equations, and the Lifson--Jackson and Zwanzig effective diffusivity in a ``rough'' energy potential.
Higher-order truncations of the BGK hierarchy extend classical models and yield five results with direct implications for the understanding and interpretation of diffusion processes over observable scales.
(i) The BGK moment hierarchy and Langevin dynamics can yield identical mean-square displacements but only the former can describe non-Gaussian displacement statistics in these settings. 
(ii) A closed-form relaxation-time correction to the Lifson--Jackson diffusivity shows that long relaxation times can reduce the effective diffusivity well below its overdamped value. 
(iii) Finite relaxation times and metastability combined produce 
four distinct MSD regimes: ballistic, caged, hopping, and trapped, observed under 
different temporal scales. 
(iv) Momentum persistence and microscopic caging produce competing 
contributions to the long-time MSD intercept, which can thus discriminate between friction-controlled and metastability-controlled diffusion without resolving fine-scale (microscopic) motion. 
(v) The growth of the fourth displacement cumulant provides a complementary 
criterion and an estimate of the fine-scale hopping length. 
%
%
Comparisons with published data on capillary imbibition, optically trapped particles, and ions in a glassy electrolyte establish the capabilities and limitations of the proposed framework. 
\end{abstract}

\maketitle

\section{Introduction}\label{sec:intro}

Einstein's classical description of diffusion~\cite{einstein1906} treats each Brownian displacement as random and independent of the last, which results in the mean square displacement (MSD) growing linearly in time as $\avg{\Delta q^2}=2Dt$, with $D$ being the free space diffusivity defined by Fick's first law. 
However, physical carriers of mass, momentum, or energy retain memory of their velocity over a characteristic relaxation time $\tau$, as collisions progressively randomize their motion.
Over times much shorter than $\tau$ a carrier moves ballistically, $\avg{\Delta q^2}\propto t^2$, as optical-trapping experiments in gas~\cite{li2010} and in liquid~\cite{huang2011} can now show directly.
Well-known classical diffusion models account for finite relaxation times and velocity memory effects for different physical settings, such as diffusion in free space and in ``rough'' energy landscapes
For example, the Ornstein--F\"urth theory~\cite{uhlenbeck1930} describes the MSD of an inertial Brownian particle across ballistic and diffusive regimes. 
Similarly, the telegraph equation for a persistent random walk~\cite{goldstein1951,kac1974} yields a hyperbolic, wave-like diffusion equation that reproduces the exact same MSD. 
Extending the Ornstein--Uhlenbeck framework to a harmonically bound Brownian particle~\cite{uhlenbeck1930,chandrasekhar1943} introduces a finite positional relaxation time within a parabolic potential well, causing the mean-squared displacement to saturate at long times. 
Additional examples of extended diffusion descriptions include the Bosanquet equation~\cite{bosanquet1923}, which adds inertia to Washburn's law of capillary imbibition~\cite{washburn1921}, which explains the early inertial stage of capillary rise~\cite{quere1997}. 
For so-called ``rough'' energy landscapes with fine-scale features much smaller than the observable carrier motion, classical effective-diffusion theories such as those of Lifson and Jackson~\cite{lifson1962} and Zwanzig~\cite{zwanzig1988}, as well as the more recent dual-scale theory of Ref.~\cite{colosqui2019}, are derived in the overdamped limit of negligible relaxation times with $\tau \to 0$.

Two distinct regime crossovers frame the problem of describing diffusive transport across arbitrarily fine and coarse time and length scales. 
The first arises when the characteristic timescale of the motion or external forcing becomes comparable to the relaxation time $\tau$. 
For example, the Bhatnagar--Gross--Krook (BGK) equation~\cite{bgk1954} predicts that diffusion of momentum and the flow driven by a plate oscillating at frequency $\omega$ transitions from a Newtonian viscous response for $\omega\tau \to 0$ to elastic dynamics for $\omega\tau \to \infty$ \cite{yakhot2007stokes,colosqui2010lattice}. 
The same framework predicts propagating shear waves in simple fluids, rather than purely diffusive decay, when the Weissenberg number $\Wi = \tau\nu k^2$ ($\nu$ is the kinematic viscosity and $k$ is the wavenumber) is large~\cite{colosqui2009propagating}, and reproduces the viscous-to-viscoelastic transition reported for nanomechanical resonators in gases near $\omega\tau \approx 1$~\cite{karabacak2007high}, with Hermite-moment expansions of the BGK equation capturing these transitions order by order~\cite{shan2006,chen2007,colosqui2010}. 
For a single diffusing coordinate, this viscoelastic transition corresponds directly to the crossover from ballistic to diffusive motion, where the ratio of $\tau$ to the observation time, or to the oscillation period of a confining potential, plays the role of the Weissenberg number.
The second type of crossover is induced by fine-scale metastable states that cannot be directly observed from the carrier trajectories. 
Localized nanoscale features of physical or chemical origin can generate energy barriers of several $\kB T$ on length scales far smaller than the macroscopic system. 
As the system approaches equilibrium, its evolution shifts from a dynamic regime, governed by well-defined damping coefficients, to a kinetic regime of anomalously slow, thermally activated transitions governed by rate equations~\cite{colosqui2019,nandyala2025dynamic}. 
These dynamic-to-kinetic crossovers arise in two classes of systems, each in essence governed by diffusion in a coarse energy well with fine nanoscale metastability: Brownian particles trapped at interfaces, including adsorbing colloids~\cite{colosqui2013,rahmani2016colloidal}, orientation-locked nanoparticles~\cite{razavi2014nanoparticles}, and wall-trapped nanoparticles~\cite{yin2018dynamic,singletary2024kinetic} that move by stick--slip~\cite{singletary2024surface}; and wetting and liquid transport in confinement, including wetting of terraced nanostructures~\cite{colosqui2015}, droplet spreading~\cite{jose2018physical}, capillary drainage~\cite{colosqui2016}, and imbibition~\cite{zhao2023}.

The classical diffusion models described above cannot account for nontrivial behaviors that can arise when the two types of regime crossovers overlap; that is, when velocity memory and trapping at a fine-scale cage act together. 
Such an overlap is common in nanoscale transport, where a carrier velocity that persists for a short time $\tau$ moves a particle over distances $\lambda=(\kB T/m)^{1/2}\tau$ comparable to the size of fine-scale (nanoscale or atomic scale) features of the energy landscape.
Previous work demonstrated that high-order macroscopic transport equations can be systematically derived from the BGK kinetic equation by climbing its hierarchy of Hermite velocity moments~\cite{colosqui2010}.
Ferrando et al.~\cite{ferrando1993strong} employed matrix continued fractions 
to solve the BGK equation for diffusion in a periodic potential, obtaining 
the diffusion coefficient, jump rate, and mean-square jump length in the 
high-barrier regime. 
Subsequent studies characterized the distribution of jump lengths within 
the strong-collision framework~\cite{ferrando2000long} and employed 
continuous-time random walks to describe the underdamped hopping dynamics 
of individual atoms in optical lattices~\cite{dechant2019ctrw}.

In this work, we employ the BGK Hermite--Fourier hierarchy,solved by matrix continued fractions, to describe the motion of a single carrier exchanging momentum and energy with a heat bath at constant temperature. 
We consider four physical settings: free-space diffusion (case 1), trapping in a coarse energy well (case 2), diffusion in the presence of fine-scale metastable states (case 3), and trapping in a coarse energy well with fine-scale metastable states (case 4).
We report two fundamental findings about the Hermite hierarchy: (1) it recovers each of the classical finite-$\tau$ models as an exact limit or at a specific order, and (2) it extends them with predictions that these models do not give. 
In particular, the dependence of fourth-order displacement statistics on the type of collision, a closed-form relaxation-time correction to the Lifson--Jackson diffusivity and its long-flight limit, the competition between inertia and caging in the long-time MSD, and the MSD of a coarse well with fine-scale metastability. 
We verify these predictions against Langevin and kinetic Monte Carlo simulations of the corresponding diffusion processes and assess their physical validity through comparisons with published data for capillary imbibition, optically trapped particles, colloids in periodic light fields, and lithium ions in a glassy solid electrolyte interphase. 
These comparisons establish the range of applicability of the proposed unified description for non-Fickian diffusion and identify the physical mechanisms responsible for its limitations.

\section{Non-Fickian Diffusion via Boltzmann-BGK Dynamics}\label{sec:model}
This section presents the proposed framework to produce non-Fickian diffusion descriptions via successive truncations of the Boltzmann--BGK moment hierarchy, which leads to high-order diffusion equations that represent memory in time and nonlocal spatial effects. 
We apply the derived models to four canonical problems for a Brownian carrier: (Case 1) diffusion in uniform free space , (Case 2) trapping in a smooth harmonic well observable on macroscopic scales, (Case 3) diffusion in free space with multiple fine-scale metastable states separated by a small period $\ell'$, for which the attempt time to escape a fine well can be comparable to the relaxation time $\tau$, and (Case 4) trapping in a harmonic well with such fine-scale metastable states.
\subsection{The Boltzmann-BGK equation}
We consider a classical particle with spatial coordinate $q$, velocity $v$, and effective mass $m$, moving in an energy potential $U(q)$ while exchanging momentum and energy with a stationary heat bath at constant temperature $T$.
The evolution of the phase-space probability density $f(q,v,t)$ is modeled by the Boltzmann--BGK equation with a single relaxation time $\tau$~\cite{bgk1954},
\begin{equation}
\frac{\partial f}{\partial t}
+ v\,\frac{\partial f}{\partial q}
- \frac{1}{m}\,\frac{\partial U}{\partial q}\,\frac{\partial f}{\partial v}
= -\frac{f-f^{eq}}{\tau},
\label{eq:bgk}
\end{equation}
where the local equilibrium distribution is 
\begin{equation}
f^{eq}=\rho\,\phi_\theta(v),
\qquad
\phi_\theta(v)=
\frac{\exp(-v^2/2\theta)}{\sqrt{2\pi\theta}}.
\end{equation}
Here, the number density $\rho(q,t)=\int f\,\dd v$ is the zeroth velocity moment of $f$, and $\theta=\kB T/m$, with $\kB$ denoting the Boltzmann constant.
The friction coefficient is $\xi=m/\tau$, and the diffusion coefficient obeys the Einstein relation
\begin{equation}
D = \theta\,\tau = \kB T/\xi .
\label{eq:einstein}
\end{equation}
Hence, the overdamped (Smoluchowski) dynamics corresponds to the limit $\tau\to0$ at fixed $D$.

\paragraph*{BGK vs. Langevin relaxation dynamics.}
The BGK collision term on the right-hand side of Eq.~\eqref{eq:bgk} represents stochastic collisions with the heat bath that occur at random times with mean rate $1/\tau$. 
Each collision event fully resets the particle velocity to a new value drawn from the Maxwellian distribution $\phi_\theta(v)$.
These ``strong'' BGK-type collisions differ from the ``weak'' collisions modeled via Langevin dynamics, for which the particle velocity relaxes dynamically under friction through the cumulative effect of multiple ``weak'' impacts modeled by a Gaussian white-noise force.
These ``strong'' and ``weak'' collision treatments can produce identical velocity and position autocorrelations, and hence the same MSD, but they can differ substantially in their higher-order displacement statistics and for nonlinear potentials. 
The Langevin treatment of collisions is mathematically equivalent to the classical Fokker--Planck (Kramers) description in phase space, which reduces to the well-known Smoluchowski diffusion equation with $D=\theta\tau$ in the overdamped limit $\tau\to0$~\cite{chandrasekhar1943}$\tau \to 0$.
We will thus compare the ``strong'' BGK and ``weak'' Langevin collision treatments and their resulting relaxation dynamics when studying diffusion under different settings.

\subsection{Four canonical problems}
\begin{figure}[t]
\centering
\includegraphics[width=0.7\textwidth]{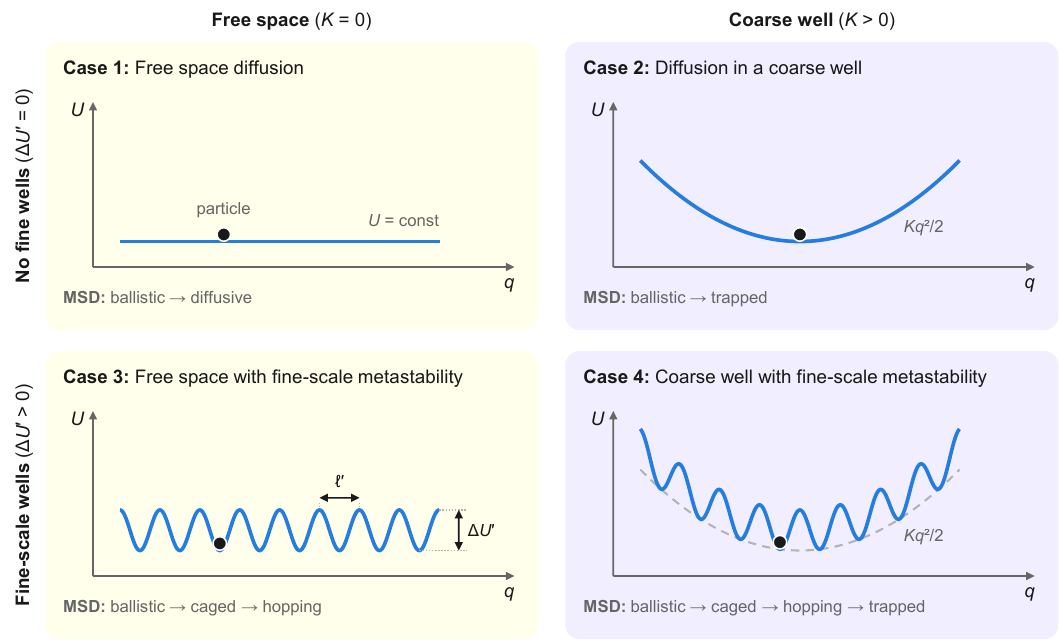}
\caption{Four canonical diffusion settings modeled by the potential in Eq.~\eqref{eq:pot}.
The left and right columns correspond to unconfined motion ($K=0$) and harmonic confinement ($K>0$), respectively. The top and bottom rows correspond to the absence ($\Delta U'=0$) and presence ($\Delta U'>0$) of fine-scale energy barriers with small spatial period $\ell'$.
When the characteristic time scales are sufficiently separated, the MSD exhibits the following sequence of regimes: (case 1) ballistic and diffusive; (case 2) ballistic and trapped;
(case 3) ballistic, caged, and hopping; and (case 4) ballistic, caged, hopping, and trapped.}
\label{fig:cases}
\end{figure}

We examine the BGK moment hierarchy in four canonical settings corresponding to diffusion in free space and in a harmonic potential, with and without fine-scale metastability 
(Fig.~\ref{fig:cases}).
These four problems are described using the model potential~\cite{zwanzig1988,colosqui2019}
\begin{equation}
U(q) = \frac{K}{2}\,q^2 + 
\frac{\Delta U'}{2}\cos\!\Big(\frac{2\pi q}{\ell'}\Big).
\label{eq:pot}
\end{equation}
where $K$ is the stiffness of the coarse-scale harmonic potential, $\Delta U'$ is the characteristic fine-scale energy barrier, and $\ell'$ is the spatial period of the modeled fine-scale ``roughness'', which is typically not resolved by coarse-scale observations.
The four studied cases are defined as follows: 
(1) free space for $K=0$ and $\Delta U'=0$); 
(2) harmonic confinement for $K>0$ and $\Delta U'=0$; 
(3) fine-scale metastability for ($K=0$ and $\Delta U'>0$); and 
(4) harmonic confinement with fine-scale energy barriers for $K>0$ and $\Delta U'>0$.

\paragraph*{Coarse- and fine-scale Weissenberg numbers.}
The importance of finite momentum relaxation at the coarse and fine spatial scales is characterized by two independent Weissenberg numbers,
\begin{equation}
\Wi_K = \omega_K\tau = \Big(\frac{K}{m}\Big)^{1/2}\tau, 
\qquad 
\Wi' = \omega'\tau = 
\pi\Big(\frac{2\Delta U'}{\kB T}\Big)^{1/2}
\frac{\lambda}{\ell'} ,
\label{eq:wi}
\end{equation}
where $\omega_K$ and $\omega'$ are the natural angular frequencies determined by the curvature at the minima of the harmonic and periodic potentials, respectively, and $\lambda=(\kB T/m)^{1/2}\tau$ is the characteristic ballistic distance traveled by the carrier over one relaxation time.
As in oscillatory flows, where $\omega\tau$ characterizes the relative importance of viscous and elastic effects~\cite{yakhot2007stokes,colosqui2009propagating,colosqui2010lattice}, Weissenberg numbers of order unity indicate significant momentum persistence or time memory.
In a harmonic well, the damping ratio $\zeta=1/(2\Wi_K)$ defines the transition from overdamped to oscillatory relaxation at $\Wi_K=1/2$.
When the coarse and fine spatial scales are widely separated, $\Wi'$ can be of order unity or larger while $\Wi_K\ll 1$. Inertia can thus govern motion within and between fine-scale metastable wells while diffusion over the coarse energy landscape remains effectively overdamped.

\subsection{The Hermite moment hierarchy}
We expand the distribution function,
\begin{equation}
f(q,v,t) = \phi_\theta(v) \sum_{n=0}^{\infty} a_n(q,t)\,\mathrm{He}_n(v/\sqrt{\theta}),
\label{eq:fseries}
\end{equation}
in the Hermite velocity polynomials $\mathrm{He}_n$ that satisfy the orthogonality relation
$\int\phi_\theta\,\mathrm{He}_m\mathrm{He}_n\,\dd v =n!\,\delta_{mn}$.
The n-order coefficient is thus given by $a_n=(n!)^{-1}\int f\,\mathrm{He}_n\,\dd v$, 
with the first two coefficients defining the probability number density $\rho=a_0$ and flux $j=\sqrt{\theta}\,a_1$.
Projection of the BGK equation onto the Hermite basis yields the moment hierarchy~\cite{colosqui2010}
\begin{equation}
\frac{\partial a_n}{\partial t} + \sqrt{\theta}\,
\left[
\frac{\partial a_{n-1}}{\partial q}
+ \beta\,a_{n-1}\frac{\partial U}{\partial q}
+ (n+1)\frac{\partial a_{n+1}}{\partial q}
\right]
= -\,(1-\delta_{n0})\,\frac{a_n}{\tau},
\label{eq:hier}
\end{equation}
where $\beta=1/(\kB T)$ and $a_{-1}\equiv 0$.
Truncating the hierarchy at $n=N$, by setting $a_{N+1}=0$, defines the model of order $N$.
A distinctive feature of the BGK collision operator with a single relaxation time is that all nonconserved velocity modes ($n\geq 1$) relax at the same rate $1/\tau$, whereas the corresponding hierarchy derived from Langevin dynamics, with ``weak'' collisions, has the $n$-moment relaxation rate $n/\tau$.

\subsubsection{Solution methods}
Analytical and numerical solutions of the Hermite moment hierarchy in Eq.~\eqref{eq:hier} provide the basis for predicting the MSD, higher-order displacement statistics, and effective diffusivities in the four canonical diffusion settings considered in this work (Fig.~\ref{fig:cases}).
These solutions and their numerical verification rely on three complementary methods, which are described in detail in Appendix~\ref{app:numerics}:
\paragraph{Moment equations.} As for Langevin dynamics~\cite{uhlenbeck1930}, multiplying Eq.~\eqref{eq:hier} by $q^a$ and integrating over $q$ gives evolution equations for the moments $\mu_{a,n}=\int q^a a_n\,\dd q=\avg{q^a\,\mathrm{He}_n(v/\theta^{1/2})}/n!$. The equation for $n=0$ gives the time derivative of the displacement moments directly,
\begin{equation}
\frac{\dd\avg{q^a}}{\dd t}=a\,\avg{q^{a-1}v},
\label{eq:dqa}
\end{equation}
for any potential and either collision type, because the $n=0$ equation contains neither the force nor the collision term. The equations for $n\ge1$ then give the velocity-weighted moments on the right-hand side. 
In free space, for a particle that starts at $q=0$ with a Maxwellian velocity, the MSD and the fourth moment follow from
\begin{equation}
\begin{aligned}
&\frac{\dd\avg{q^2}}{\dd t}=2\avg{qv}, &&\frac{\dd\avg{qv}}{\dd t}=\theta-\frac{\avg{qv}}{\tau},\\
&\frac{\dd\avg{q^4}}{\dd t}=4\avg{q^3v}, &&\frac{\dd\avg{q^3v}}{\dd t}=3\avg{q^2v^2}-\frac{\avg{q^3v}}{\tau},\\
& &&\frac{\dd\avg{q^2v^2}}{\dd t}=6\theta\avg{qv}-\gamma_2\big(\avg{q^2v^2}-\theta\avg{q^2}\big),
\end{aligned}
\label{eq:momchain}
\end{equation}
where $\gamma_2=1/\tau$ for the BGK hierarchy and $\gamma_2=2/\tau$ for its Langevin counterpart. This set is closed because $\mu_{a,n}=0$ for $n>a$; for instance, $\mu_{1,3}=0$ gives $\avg{qv^3}=3\theta\avg{qv}$, which yields the term $6\theta\avg{qv}$. 
Integrating these equations in sequence gives $\avg{\Delta q^2}(t)$ and $\avg{\Delta q^4}(t)$ exactly (Sec.~\ref{sec:free}). 
The MSD is the same for all collision types, whereas the fourth moment depends on $\gamma_2$. 
At the telegraph order ($N=1$), $a_2$ is absent and $\avg{q^2v^2}=\theta\avg{q^2}$. 
For a force linear in $q$, the same procedure applied to the joint moments of displacement, velocity, and initial position again gives a closed linear system (see Appendix~\ref{app:moments}).
\paragraph{Matrix continued fractions.} In a periodic potential, here Eq.~\eqref{eq:pot} with $K=0$, we expand each Hermite coefficient in Fourier modes, $a_n(q,t)=\sum_{|p|\le P}a_{n,p}(t)\,e^{ik_pq}$ with $k_p=2\pi p/\ell'$. In this basis, the derivative $\frac{\partial}{\partial q}$ in Eq.~\eqref{eq:hier} becomes multiplication by $ik_p$, and the force term $\beta\,\frac{\partial U}{\partial q}\,a_{n-1}$ couples each Fourier mode $p$ only to its neighbors $p\pm1$. Collecting the $2P+1$ Fourier coefficients of Hermite mode $n$ in a vector $\mathbf c_n$ and transforming from time to frequency $\omega$, Eq.~\eqref{eq:hier} becomes a three-term recursion that couples $\mathbf c_n$ only to $\mathbf c_{n-1}$ and $\mathbf c_{n+1}$ [Eq.~\eqref{eq:mcf}], through matrices $\mathbf Q_n^-$, $\mathbf Q_n$, and $\mathbf Q_n^+$ that contain the streaming, collision, and force terms. Truncating at $\mathbf c_{N+1}=0$ and eliminating the unknowns from $n=N$ downward gives $\mathbf c_n=\mathbf S_n\mathbf c_{n-1}$, with
\begin{equation*}
\mathbf S_1=-\Big[\mathbf Q_1-\mathbf Q_1^+\Big(\mathbf Q_2-\mathbf Q_2^+\big(\mathbf Q_3-\cdots\big)^{-1}\mathbf Q_3^-\Big)^{-1}\mathbf Q_2^-\Big]^{-1}\mathbf Q_1^- ,
\end{equation*}
a matrix continued fraction~\cite{ferrando1993strong,ferrando2000long} whose evaluation requires one inversion of a $(2P+1)\times(2P+1)$ matrix per Hermite mode. Because the velocity is carried by the first Hermite mode ($j=\theta^{1/2}a_1$), the solution for $\mathbf c_1$ gives the frequency-dependent diffusivity $D(\omega)=\int_0^\infty C(t)\,e^{i\omega t}\,\dd t$, the one-sided Fourier transform of the velocity autocorrelation function $C(t)=\avg{v(t)v(0)}$. In practice, we solve the adjoint (backward) form of the hierarchy, which has the same structure and gives $D(\omega)$ directly (Appendix~\ref{app:numerics}). The zero-frequency limit $D(0)$ is the long-time diffusivity, and the imaginary part of $D(\omega)$ at low frequency gives the MSD intercept (Sec.~\ref{subsec:intercept}). For a stationary ensemble, $\avg{\Delta q^2}=2\int_0^t(t-s)\,C(s)\,\dd s$; because $C(t)$ is real and even, $C(t)=(2/\pi)\int_0^\infty\mathrm{Re}\,D(\omega)\cos\omega t\,\dd\omega$, and the MSD follows as
\begin{equation}
\avg{\Delta q^2}(t) = \frac{4}{\pi}\int_0^\infty \mathrm{Re}\,D(\omega)\,\frac{1-\cos\omega t}{\omega^2}\,\dd\omega .
\label{eq:msdspec}
\end{equation}
%
%
%
%
\paragraph{Kinetic Monte Carlo simulation.} We simulate directly the stochastic process described by Eq.~\eqref{eq:bgk} with Newtonian dynamic trajectories interrupted by collisions at Poisson-distributed times; at which the velocity is redrawn from the Maxwellian distribution. 
This numerical process is the stochastic-collision thermostat of Andersen~\cite{andersen1980} and it realizes the BGK model exactly. 
Hence, our Kinetic Monte Carlo (KMC) simulations provide an independent check of analytical results.
Details on the numbers of trajectories, time step, and initial conditions for the KMC simulations are provided in the appendix and results section. 


\section{Case 1: Free-Space Diffusion}\label{sec:free}

\subsection{Recovery of classical diffusion models}

In free space ($\frac{\partial U}{\partial q}=0$), the velocity modes $a_1,\ldots,a_N$ can be eliminated from Eq.~\eqref{eq:hier}, which leaves one closed equation for the density $\rho$ at each truncation order $N$~\cite{colosqui2010}:
\begin{align}
N=1:&\quad \Big(1+\tau\frac{\partial}{\partial t}\Big)\frac{\partial\rho}{\partial t} = D\,\frac{\partial^2\rho}{\partial q^2}, \label{eq:N1}\\
N=2:&\quad \Big(1+\tau\frac{\partial}{\partial t}\Big)^{2}\frac{\partial\rho}{\partial t} = D\,\Big(1+3\tau\frac{\partial}{\partial t}\Big)\frac{\partial^2\rho}{\partial q^2}, \label{eq:N2}\\
N=3:&\quad \Big(1+\tau\frac{\partial}{\partial t}\Big)^{3}\frac{\partial\rho}{\partial t} = D\,\Big(1+\tau\frac{\partial}{\partial t}\Big)\Big(1+6\tau\frac{\partial}{\partial t}\Big)\frac{\partial^2\rho}{\partial q^2} - 3\tau D^2\,\frac{\partial^4\rho}{\partial q^4}. \label{eq:N3}
\end{align}
Equation~\eqref{eq:N1} is the telegraph (Cattaneo) equation of the persistent random walk~\cite{goldstein1951,kac1974}: a density pulse spreads as a damped wave at short times and diffusively at long times. Each higher order adds one time derivative, and a fourth-order spatial derivative first appears at $N=3$.

The effect of these extra terms is easiest to see for a density wave $e^{ikq}$. In the exact BGK model, the slowest such wave decays at the rate $-s(k)=Dk^2-\tau D^2k^4+4\tau^2D^3k^6-\dots$, and the equation of order $N$ reproduces the first $N$ terms of this series exactly. Fick's law keeps only the first term. The second term, which is first reproduced at $N=2$, controls the shape of the displacement distribution: it sets the long-time fourth cumulant of the displacement, $24\tau D^2t$, and hence the non-Gaussian parameter $\alpha_2\to2\tau/t$ (Sec.~\ref{subsec:shape}). The telegraph equation gives this term the wrong sign, and Langevin dynamics gives zero. Every truncation of the hierarchy is stable at all wavelengths (Appendix~\ref{app:numerics}), whereas simply adding the $k^4$ term to Fick's law would produce short-wavelength modes that grow without bound.

The displacement moments follow from the moment equations, Eq.~\eqref{eq:momchain}. For a particle that starts at $q=0$ with a Maxwellian velocity, the moment of order $2n$ involves only the Hermite modes up to $a_n$, so it is exact for every truncation with $N\ge n$. In particular, the MSD is already exact at $N=1$:
\begin{equation}
\avg{\Delta q^2} = 2D\big[t - \tau\,(1 - e^{-t/\tau})\big].
\label{eq:msd}
\end{equation}
This is the classical Ornstein--F\"urth result for an inertial Brownian particle~\cite{uhlenbeck1930}. The MSD grows ballistically, $\avg{\Delta q^2}=\theta t^2$, for $t\ll\tau$ and diffusively, $\avg{\Delta q^2}=2D(t-\tau)$, for $t\gg\tau$ [Fig.~\ref{fig:free}(a)]. The corresponding frequency-dependent diffusivity has the Drude form, $D(\omega)=D/(1-i\omega\tau)$.

\subsection{Non-Gaussian displacement statistics}\label{subsec:shape}

\begin{figure*}[t]
\includegraphics[width=\textwidth]{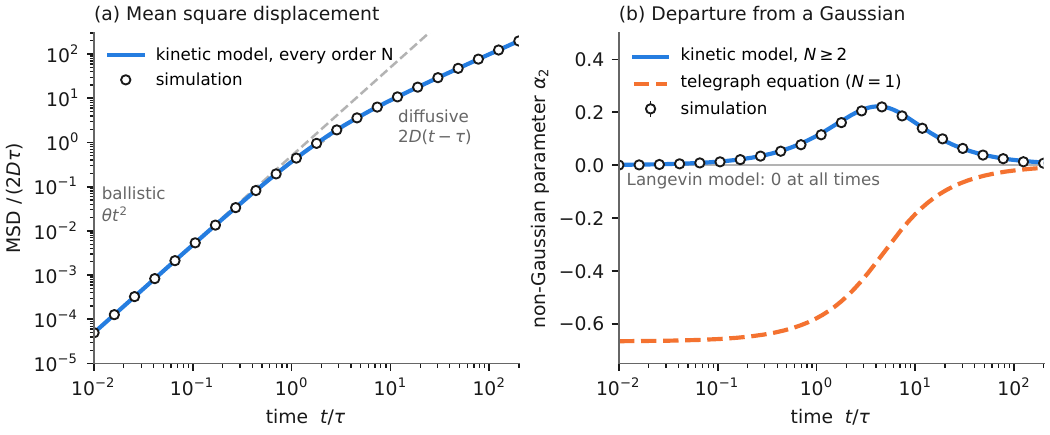}
\caption{Case 1, free space. (a) MSD, Eq.~\eqref{eq:msd}, which is exact at every Hermite order $N\ge1$; gray lines mark the ballistic and diffusive limits. (b) Non-Gaussian parameter: exact BGK result ($N\ge2$), telegraph equation ($N=1$), and Langevin value (zero). Circles in both panels are kinetic Monte Carlo (KMC) simulations; time is in units of the relaxation time $\tau$.}
\label{fig:free}
\end{figure*}

The MSD is the same for every truncation order $N\ge1$ and for both collision types, but the fourth moment is not. With $u=t/\tau$, integrating Eq.~\eqref{eq:momchain} gives
\begin{equation}
\begin{split}
\avg{\Delta q^4}_{N\ge 2} &= 12\,\theta^2\tau^4\big[(u^2-6) + (2u^2+6u+6)\,e^{-u}\big],\\
\avg{\Delta q^4}_{N=1} &= 12\,\theta^2\tau^4\big[(u^2-4u+6) - (2u+6)\,e^{-u}\big].
\end{split}
\label{eq:q4}
\end{equation}
The non-Gaussian parameter $\alpha_2=\avg{\Delta q^4}/(3\avg{\Delta q^2}^2)-1$~\cite{rahman1964} measures the departure from a Gaussian distribution, for which it vanishes. For the BGK model, $\alpha_2$ is positive, peaks at 0.223 at $t\approx4.2\tau$, and decays as $2\tau/t$ [Fig.~\ref{fig:free}(b)].

The origin of this positive $\alpha_2$ is simple. Between collisions the particle moves at constant velocity, and each collision draws a new, independent velocity from the Maxwellian. For a given sequence of collision times, the displacement $\Delta q=\sum_jv_j\Delta t_j$ is therefore a sum of independent Gaussian terms, and is itself Gaussian with variance $S=\theta\sum_j\Delta t_j^2$. The flight durations $\Delta t_j$, however, are random, so $S$ changes from one collision history to another. Averaging over histories gives $\avg{\Delta q^2}=\avg{S}$ and $\avg{\Delta q^4}=3\avg{S^2}$, and hence
\begin{equation}
\alpha_2=\frac{\operatorname{Var}(S)}{\avg{S}^2}\ge0 .
\label{eq:a2mix}
\end{equation}
The displacement distribution is thus a mixture of Gaussians of different widths. Non-Gaussian displacements therefore arise in a uniform medium at a single temperature and with a single relaxation time, without any spread of mobilities or energy barriers. Equation~\eqref{eq:a2mix} also holds in three dimensions when each collision redraws all velocity components. The telegraph equation instead gives $\alpha_2<0$, tending to $-2/3$ as $t\to0$, because it carries all the probability on two sharp fronts at $q=\pm\sqrt{\theta}\,t$. Langevin dynamics gives $\alpha_2=0$ at all times, because its displacements are exactly Gaussian.

KMC simulations of $4\times10^5$ trajectories agree with Eqs.~\eqref{eq:msd} and~\eqref{eq:q4} within sampling error (Fig.~\ref{fig:free}, circles). A linear MSD together with a positive, slowly decaying $\alpha_2$ is the ``Fickian yet non-Gaussian'' behavior reported for colloids~\cite{wang2009,chubynsky2014}. Here it arises solely from strong collisions with a single relaxation time. Monte Carlo calculations for a dilute hard-sphere gas likewise show non-Gaussian single-particle displacements without any energy landscape~\cite{yamaguchi2001}.

At long times, Eq.~\eqref{eq:msd} approaches the line $2D(t+T_c)$ with $T_c=-\tau$: the initial ballistic stage delays the diffusive asymptote by one relaxation time. This intercept is used in Sec.~\ref{subsec:intercept}.

\section{Case 2: Diffusion in a Harmonic Well}\label{sec:trap}

\subsection{Recovery of harmonic Brownian motion}

For a linear force, the mean position and velocity obey closed equations at every order $N\ge1$: $\dd\avg{q}/\dd t=\avg{v}$ and $\dd\avg{v}/\dd t=-\omega_K^2\avg{q}-\avg{v}/\tau$, the equations of a damped harmonic oscillator. For particles that start from equilibrium in the well, they give the MSD
\begin{equation}
\avg{\Delta q^2} = \frac{2\kB T}{K}\,\big[1-C_q(t)\big], \qquad
C_q(t) = \frac{r_+e^{-r_- t}-r_-e^{-r_+ t}}{r_+-r_-}, \qquad r_\pm = \frac{1\pm\sqrt{1-4\,\Wi_K^2}}{2\tau},
\label{eq:harm}
\end{equation}
where $C_q(t)$ is the normalized position autocorrelation function and $r_\pm$ are the two relaxation rates of the oscillator. (For particles released at the bottom of the well, the plateau would be $\kB T/K$ instead of $2\kB T/K$.) Equation~\eqref{eq:harm} is the classical result for a harmonically bound Brownian particle~\cite{uhlenbeck1930,chandrasekhar1943}. As $\tau\to0$, it reduces to the single exponential relaxation of overdamped (Smoluchowski) dynamics, with rate $DK/\kB T$. The first correction, $r_-\approx(DK/\kB T)(1+\Wi_K^2)$, shows that inertia speeds up relaxation in a smooth well.

For $\Wi_K>1/2$, the relaxation becomes a damped oscillation, and the MSD overshoots its plateau [Fig.~\ref{fig:trap}(a)]. The first maximum is
\begin{equation}
\frac{\avg{\Delta q^2}_{\max}}{2\kB T/K} = 1 + \exp\!\Big(-\frac{\pi}{\sqrt{4\Wi_K^2-1}}\Big),
\label{eq:overshoot}
\end{equation}
which equals 1.16 at $\Wi_K=1$ and 1.60 at $\Wi_K^2=10$. Unlike the analogous threshold for shear waves in telegraph-order hydrodynamics, which is an artifact of truncation~\cite{colosqui2010}, this oscillation is physical, and its threshold is exact at every order $N\ge1$.

\subsection{Collision-dependent displacement statistics}

\begin{figure*}[t]
\includegraphics[width=\textwidth]{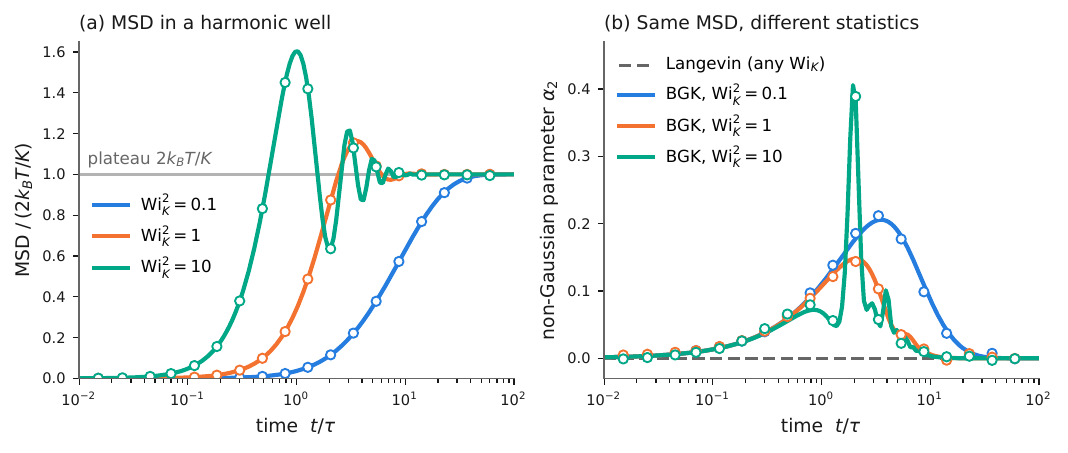}
\caption{Case 2, harmonic well. (a) MSD normalized by its plateau $2\kB T/K$ for three values of $\Wi_K^2=(\omega_K\tau)^2$; lines are Eq.~\eqref{eq:harm}. Above $\Wi_K=1/2$ the MSD overshoots the plateau. (b) Non-Gaussian parameter in the same well: strong collisions (BGK) give $\alpha_2>0$, whereas weak collisions (Langevin) give exactly zero, although both give the MSD of panel (a). Circles are KMC simulations.}
\label{fig:trap}
\end{figure*}

For a linear force, the joint moments of displacement, velocity, and initial position up to fourth order also obey a closed set of linear equations (Appendix~\ref{app:moments}). Their solution gives $\avg{\Delta q^4}$ and $\alpha_2$ exactly for both collision types. Langevin dynamics gives $\alpha_2=0$ at every $\Wi_K$, because a linear system driven by Gaussian noise stays Gaussian. The BGK model gives $\alpha_2>0$ [Fig.~\ref{fig:trap}(b)]: the maximum is 0.21 at $t\approx3.5\tau$ for $\Wi_K^2=0.1$ and 0.15 at $t\approx2.1\tau$ for $\Wi_K=1$. For $\Wi_K^2=10$, $\alpha_2$ reaches 0.41 near the first minimum of the MSD, where particles that have not yet collided return close to their starting point.

Strong and weak collisions thus give the same MSD but different fourth-order statistics. A heavy particle in a dilute gas changes its velocity through many small kicks (weak collisions) and should show $\alpha_2\approx0$. A tracer among molecules of similar or larger mass can lose most of its velocity in a single collision and may be closer to the BGK limit, although real collisions rarely randomize the velocity completely. In molecular simulations, the two limits can also be distinguished by the autocorrelation of $v^2-\theta$, which decays as $e^{-t/\tau}$ for strong collisions, since one collision erases $v^2$, and as $e^{-2t/\tau}$ for weak collisions, in free space. KMC simulations of $2\times10^5$ trajectories agree with both panels of Fig.~\ref{fig:trap} within sampling error.

\paragraph*{Limits of a single relaxation time.} Equation~\eqref{eq:harm} assumes that the bath removes momentum exponentially, with one relaxation time. A colloidal particle in an unbounded liquid also displaces the surrounding fluid, and the entrained fluid acts back on the particle. This hydrodynamic memory produces a long-time tail in the velocity autocorrelation function and an added-mass effect, so optically trapped spheres in liquids show resonances and anticorrelations that a single-$\tau$ model cannot reproduce~\cite{franosch2011,huang2011}. Case 2 therefore applies when momentum relaxation is close to exponential, for example in gases, in strongly confined liquids, or for particles much denser than the surrounding fluid.

\section{Case 3: Diffusion with Fine-Scale Metastability}\label{sec:rough}

\subsection{Recovery of the Lifson--Jackson diffusivity}

In a periodic potential, the long-time diffusivity $D'_\tau$ is the zero-frequency limit of $D(\omega)$. Ferrando \emph{et al.} computed it numerically by matrix continued fractions for high barriers~\cite{ferrando1993strong}; here we also obtain closed-form results. Because the potential repeats, $D'_\tau$ follows from a steady-state problem on a single period (the cell problem), which can be solved order by order in the hierarchy (Appendix~\ref{app:derivations}). At $N=1$, for any $\tau$, it gives the Lifson--Jackson formula~\cite{lifson1962}:
\begin{equation}
D'=\DLJ = \frac{D}{\avg{e^{\beta U}}\,\avg{e^{-\beta U}}},
\label{eq:lj}
\end{equation}
where $\avg{\cdot}$ denotes an average over one period. The factor $\avg{e^{\beta U}}\avg{e^{-\beta U}}\ge1$ measures how strongly the landscape slows the particle. For the sinusoid of Eq.~\eqref{eq:pot}, $D'=D/I_0(\beta\Delta U'/2)^2$, where $I_n$ is the modified Bessel function of the first kind of order $n$.

\subsection{Finite-relaxation-time correction}

At $N=2$, the cell problem still has a closed-form solution (Appendix~\ref{app:derivations}):
\begin{equation}
D'_\tau = \frac{\DLJ}{1 + 2D\tau\,\beta^2\,\avg{\big(\frac{\partial U}{\partial q}\big)^2 e^{\beta U}} / \avg{e^{\beta U}}}
\;\;\xrightarrow{\ \text{sinusoid}\ }\;\; \frac{\DLJ}{1+2\,\Wi'^2\,I_1(\beta\Delta U'/2)/I_0(\beta\Delta U'/2)} .
\label{eq:d2}
\end{equation}
The correction grows with $\Wi'^2\propto(\lambda/\ell')^2$: inertia matters once a particle travels an appreciable fraction of a fine well between collisions. Higher Hermite orders do not change the term linear in $\Wi'^2$, so this leading correction is exact for the full hierarchy. For $\beta\Delta U'=4$, the initial slope of $1-D'_\tau/\DLJ$ with respect to $\Wi'^2$ is $2I_1/I_0=1.40$, and the converged hierarchy gives 1.39. Langevin dynamics gives half this slope (0.70), because its second velocity mode relaxes twice as fast.

We write the full result as $D'_\tau=D'\,G(\Wi',\beta\Delta U')$. Throughout, the bare diffusivity $D$, the temperature $T$, and hence the friction coefficient $\xi=\kB T/D$ are held fixed. Increasing $\Wi'$ in a given landscape therefore means increasing the mass, and with it $\tau=m/\xi$, so $G$ compares diffusivities at equal friction. The second-order result, Eq.~\eqref{eq:d2}, is accurate only for small $\Wi'$. At $\Wi'=1$ and $\beta\Delta U'=4$, it gives $G=0.417$, whereas the converged hierarchy gives 0.675; at large $\Wi'$, it decays to zero as $1/\Wi'^2$ instead of approaching the finite plateau discussed next [Fig.~\ref{fig:rough}(a), dash-dotted line]. Beyond small $\Wi'$, the higher Hermite modes are therefore essential.

\paragraph*{Long-flight limit.} As $\Wi'$ increases, particles cross several fine wells between collisions, and $G$ levels off at a finite value. When the distance traveled between collisions greatly exceeds the period $\ell'$, a particle with energy below the barrier only oscillates inside one well, whereas a particle with energy above the barrier travels across the landscape at a nearly constant mean speed until its next collision. Only the latter contributes to long-time transport, and
\begin{equation}
G_\infty = \avg{\bar v(E)^2}_{\rm eq}\,\avg{e^{\beta U}}\avg{e^{-\beta U}}/\theta ,
\label{eq:ginf}
\end{equation}
where $\bar v(E)$ is the velocity averaged over an orbit of energy $E$ (zero for bound orbits) and $\avg{\cdot}_{\rm eq}$ is the equilibrium average over position and velocity (Appendix~\ref{app:derivations}). For $\beta\Delta U'=4$, $G_\infty=0.508$, and $G_\infty$ decreases with barrier height: 0.81, 0.66, 0.51, 0.44, 0.41, and 0.38 for $\beta\Delta U'=1$, 2, 4, 6, 8, and 10.7. The corresponding limit for Langevin dynamics, in which the energy changes slowly between orbits instead of being reset by each collision, was derived by Hairer and Pavliotis~\cite{hairer2008ballistic}.

\paragraph*{Numerical results.} The converged hierarchy and the KMC simulations agree where both are available, $\Wi'^2=0.3$--10 [Fig.~\ref{fig:rough}(a)]. At larger $\Wi'$, the simulations approach $G_\infty$, whereas the Langevin curve departs from the BGK results once $\Wi'\gtrsim1$. The hierarchy curves end at $\Wi'^2=10$ because, for strong collisions, long flights excite many Hermite and Fourier modes and convergence becomes slow: at $\Wi'^2=30$, doubling $N$ from 1280 still changes $G$ by 0.6\% (Table~\ref{tab:conv}). Only simulations are therefore shown at larger $\Wi'$; the Langevin curve, which converges faster because its mode $n$ relaxes at the rate $n/\tau$, is shown over the same range for comparison.

Our hierarchy also reproduces the matrix-continued-fraction results of Ferrando, Spadacini, and Tommei for both collision types and a barrier of $8\,\kB T$~\cite{ferrando1993strong}: the median deviation is 1.5\% (largest 3.6\%, comparable to the uncertainty of digitizing their figure) over $\Wi'^2=0.16$--16 (Fig.~S3 of the Supplementary Material~\cite{supp}). The features they reported are also recovered: strong collisions give the lower diffusivity at small $\Wi'$ and the higher one at large $\Wi'$, the two curves cross near $\Wi'^2=1.3$, and weak collisions give a jump rate 1.25 times higher at $\Wi'^2=4$ (about 1.2 in Ref.~\cite{ferrando1993strong}). At $\Wi'^2=33$, the strong-collision $G$ for this barrier is 0.414, close to $G_\infty=0.41$.

\paragraph*{Consequence for barrier estimates.} Neglecting the relaxation-time correction biases barrier heights inferred from measured diffusivities. If data at $\Wi'=1$ are analyzed with the overdamped Lifson--Jackson formula, solving $D/I_0(\beta\Delta U'/2)^2=D'_\tau$ gives a barrier of 4.55$\,\kB T$ instead of $4\,\kB T$, an overestimate of 0.55$\,\kB T$; the high-barrier estimate of this error, $\kB T\ln(1/G)$, gives 0.39$\,\kB T$.

\subsection{Long-time MSD intercept}\label{subsec:intercept}

At long times the MSD becomes a straight line, but this line need not pass through the origin, and its intercept carries information about the short-time dynamics. For stationary diffusion in the periodic potential ($K=0$), the MSD follows from the velocity autocorrelation function $C_v(t)=\avg{v(t)v(0)}$:
\begin{equation}
\avg{\Delta q^2}(t)=2\int_0^t(t-s)\,C_v(s)\,\dd s=2t\int_0^t C_v(s)\,\dd s-2\int_0^t s\,C_v(s)\,\dd s .
\label{eq:msdC}
\end{equation}
If $C_v$ decays fast enough that $\int_0^\infty s|C_v(s)|\,\dd s$ is finite, the MSD approaches the line $2D'_\tau(t+T_c)$ at long times, with the intercept time
\begin{equation}
T_c=-\frac{1}{D'_\tau}\int_0^\infty s\,C_v(s)\,\dd s .
\label{eq:tcint}
\end{equation}
The same integral is the first-order term of the low-frequency expansion $D(\omega)\approx D'_\tau+i\omega\int_0^\infty s\,C_v(s)\,\dd s$, so the hierarchy gives $T_c$ directly:
\begin{equation}
T_c = -\lim_{\omega\to0}\frac{\operatorname{Im}\,D(\omega)}{\omega\,D'_\tau}.
\label{eq:tc}
\end{equation}

Two effects compete in $T_c$. Momentum persistence keeps $C_v$ positive at short times and delays the diffusive line: in free space, $C_v=\theta e^{-s/\tau}$ and $T_c=-\tau$ (Sec.~\ref{sec:free}). Caging does the opposite: the velocity reverses at the walls of a fine well, so $C_v$ develops a negative lobe that makes $T_c$ positive. Physically, the particle explores its cage quickly at short times and then hops slowly at long times; this fast early motion lifts the MSD, and with it the long-time asymptote, above the line $2D'_\tau t$. In the overdamped limit only the caging contribution remains, and $T_c$ is positive for any nonconstant periodic potential~\cite{dean2014approach}; it equals $\operatorname{Var}_{\rm eq}(\chi)/D'$, where $\chi$ is the periodic function defined in Sec.~\ref{subsubsec:procedure} (Supplementary Sec.~S8). A hydrodynamic long-time tail, $C_v\propto s^{-3/2}$, would instead add a term proportional to $t^{1/2}$ to the MSD, and no finite intercept would exist.

For $\beta\Delta U'=4$, the hierarchy gives $T_c/\tau=510$, 57, 8.0, and 0.29 at $\Wi'^2=0.01$, 0.1, 1, and 10, whereas $T_c\to-\tau$ for weak barriers. Figure~\ref{fig:tcmap} maps the sign of $T_c$: caging wins only above a threshold barrier that rises with $\Wi'^2$, from about $0.5\,\kB T$ at $\Wi'^2=0.01$ to $1.7\,\kB T$ at $\Wi'^2=1$ and $3.6\,\kB T$ at $\Wi'^2=10$. For a barrier of $4\,\kB T$, the intercept therefore stays positive over the whole range, but only marginally at $\Wi'^2=10$.

\paragraph*{What a positive intercept indicates.} Homogeneous friction with a single relaxation time always gives $T_c=-\tau<0$. A positive intercept therefore requires an additional effect that pulls the particle back, but this effect need not be a periodic landscape. A bath with memory, described by the generalized Langevin equation $\dot v=-\int_0^t\Gamma(t-s)v(s)\,\dd s+\eta(t)$ with the friction kernel $\Gamma(t)=(\gamma_m/\tau_m)e^{-t/\tau_m}$, gives $T_c=\tau_m-1/\gamma_m$, which is positive for $\tau_m>1/\gamma_m$ without any landscape. In the overdamped limit, the intercept can also be written in terms of the time-dependent diffusivity $D(t)=\frac12\,\dd\avg{\Delta q^2}/\dd t$ as $T_c=\int_0^\infty[D(t)/D'-1]\,\dd t$. It is positive in a periodic potential because $D(t)$ decreases from the bare value $D$ to $D'$; colloids in a periodic light field show this directly (Sec.~\ref{subsec:colloids}).

The same diagnostic applies to the frequency-dependent conductivity of noninteracting charge carriers, which is proportional to $D(\omega)$. For the Drude--Smith form used for carriers confined in nanostructures~\cite{smith2001}, $\sigma(\omega)=\sigma_0(1-i\omega\tau)^{-1}[1+c/(1-i\omega\tau)]$ with $-1<c\le0$, Eq.~\eqref{eq:tc} gives $T_c=-\tau(1+2c)/(1+c)$, which is positive for $c<-1/2$. Cocker \emph{et al.} attributed the restoring effect in this model to a diffusive current in confined regions~\cite{cocker2017}, a role played here by the fine-scale cages. In both examples, a positive $T_c$ reveals a restoring effect but not its microscopic origin.
\subsection{Distinguishing friction from caging}\label{subsec:a2caging}

A low long-time diffusivity can result either from strong friction or from fine-scale energy barriers, and the slope of the MSD cannot tell the two apart. Fourth-order displacement statistics can (Fig.~S1 and Table~S1 of the Supplementary Material~\cite{supp}). For homogeneous diffusion, strong collisions give at most $\alpha_2\approx0.22$ and, at long times, $\alpha_2\simeq2\tau/t=2D/(\theta t)$, whereas weak collisions give $\alpha_2=0$. Hopping between neighboring fine wells is instead a random walk with steps of length $\ell'$, for which $\alpha_2\simeq\ell'^2/(6D'_\tau t)$; $\alpha_2$ then reaches values of order one as particles start to escape their wells. The two mechanisms also respond oppositely to slower diffusion: the long-time $\alpha_2$ falls with the diffusivity for friction but rises for hopping at fixed $\ell'$.

Multiplying $\alpha_2$ by the MSD removes the time dependence. At long times, $\alpha_2\avg{\Delta q^2}$ approaches $4D^2/\theta$ for homogeneous diffusion with strong collisions, zero for weak collisions, and about $\ell'^2/3$ for hopping between adjacent wells. With $D_{\rm eff}$ the measured long-time diffusivity, the ratio
\begin{equation}
R=\frac{\theta\,\alpha_2\avg{\Delta q^2}}{4D_{\rm eff}^2},\qquad\text{evaluated at long times},
\label{eq:R}
\end{equation}
therefore compares the measured non-Gaussianity with that produced by friction alone at the same $D_{\rm eff}$: $R=1$ for strong collisions, $R=0$ for weak collisions, and $R\gg1$ for hopping. Simulations with barriers of 2, 4, and 6~$\kB T$ give $R=18\pm4$, $460\pm50$, and $(1.7\pm0.2)\times10^4$, and weak collisions at $4\,\kB T$ give $R=470\pm90$ (Table~S1). Evaluating $R$ requires only long-time displacement statistics and the thermal velocity variance $\theta=\kB T/m$.

\paragraph*{Hop length.} For independent hops in random directions at Poisson-distributed times, with hop lengths $\ell_h$, the product $3\alpha_2\avg{\Delta q^2}$ tends to $\avg{\ell_h^4}/\avg{\ell_h^2}$, so its square root estimates a characteristic hop length. This estimate equals $\ell'$ for hops between neighboring wells and exceeds it when particles cross several wells between collisions, as happens at large $\Wi'$~\cite{ferrando2000long}. Our simulations give $\alpha_2\avg{\Delta q^2}=(0.20$--$0.47)\,\ell'^2$, close to the nearest-neighbor value $\ell'^2/3$. The estimate assumes independent hops at Poisson-distributed times; non-Poissonian hop counts or correlated hop directions bias the inferred length.

\paragraph*{Caveats.} A value $R\gg1$ rules out homogeneous diffusion with a single relaxation time, but it is not unique to fine wells: a spread of diffusivities among particles, or a diffusivity that fluctuates in time, also increases $\alpha_2$~\cite{wang2009,chubynsky2014}. A displacement histogram with peaks at multiples of the hop length, when it can be resolved, provides direct evidence for hopping.

\paragraph*{Coarse-scale observations.} Experiments often resolve only times much longer than $\tau$ and displacements much larger than $\ell'$. On these scales the MSD is simply $2D_{\rm eff}t$, whatever mechanism limits diffusion [Fig.~\ref{fig:coarse}(a)]. Two long-time quantities still carry information about the hidden dynamics. The first is the intercept $T_c$ of Sec.~\ref{subsec:intercept}, which requires only the MSD; its offset, $2D_{\rm eff}T_c$, is comparable to the squared cage width and can be masked by the offset $2\sigma^2$ from independent localization errors of standard deviation $\sigma$. The second is the growth rate of the fourth cumulant, $\kappa_4=\avg{\Delta q^4}-3\avg{\Delta q^2}^2$, which independent Gaussian localization noise does not change but which requires fourth-order displacement statistics. At long times, $\dd\kappa_4/\dd t=24D_{\rm eff}^3/\theta$ for homogeneous diffusion with strong collisions, zero for weak collisions, and about $2D_{\rm eff}\ell'^2$ for hopping between neighboring wells [Fig.~\ref{fig:coarse}(b)]; Eq.~\eqref{eq:R} is the ratio of the measured slope to the strong-collision value. In the simulations of Fig.~\ref{fig:coarse}(b), the relative standard error of $\kappa_4$, estimated over 20 blocks of trajectories, is 7--28\% (median 11\%). The long-time slopes of the MSD and of $\kappa_4$ thus identify hopping and give its length, $[(\dd\kappa_4/\dd t)/(2D_{\rm eff})]^{1/2}$, even when the fine wells are never resolved. Section~\ref{subsec:colloids} applies this estimate to published colloid data.

\subsubsection{Analysis of displacement data}\label{subsubsec:procedure}

The tests above can be applied to measured trajectories in three stages, depending on the available data: the MSD alone, the individual displacements, and an independent value of the bare diffusivity. Each stage is applied to one Cartesian component of the displacement. Because the values of the MSD and $\kappa_4$ at different lag times are correlated, uncertainties should be estimated from independent trajectories or blocks of trajectories, not from the scatter between lag times.

\emph{From the MSD alone.}
\begin{enumerate}
\item[(i)] Fit $\avg{\Delta q^2}=2D_{\rm eff}t+b$ with a free intercept $b$ over several late time windows, and obtain $T_c=(b-2\sigma^2)/(2D_{\rm eff})$ after subtracting the localization offset. The windows should start after the motion inside a cage has relaxed and end before confinement on larger scales, drift, or poor statistics at lag times close to the record length distort the MSD. Because the relative signal, $T_c/t$, decreases with time, the windows should not be later than necessary.
\item[(ii)] Compare $T_c$ with the relaxation time $D_{\rm eff}/\theta$ that friction alone would need to produce $D_{\rm eff}$:
\begin{equation}
J=\frac{\theta\,T_c}{D_{\rm eff}} .
\label{eq:J}
\end{equation}
Homogeneous diffusion with one relaxation time gives $J=-1$ for both collision types, since both have the MSD of Eq.~\eqref{eq:msd}. A positive $J$ indicates a restoring effect, from cages or from a bath with memory (Sec.~\ref{subsec:intercept}), and $J\gg1$ is incompatible with homogeneous friction. A negative $J$ does not rule out fine wells, which coexist with $T_c<0$ for weak barriers and large $\Wi'$ (Fig.~\ref{fig:tcmap}). Because the friction-only offset, $-2D_{\rm eff}^2/\theta$, is usually far below experimental resolution, the practical test is whether $T_c$ is positive and resolved. Equivalently, $\avg{\Delta q^2}/(2t)$ plotted against $1/t$ tends to $D_{\rm eff}$ with slope $D_{\rm eff}T_c$, approaching from above when $T_c>0$. A fit residual that grows as $t^{1/2}$ points instead to hydrodynamic memory, for which no finite intercept exists.
\end{enumerate}

\emph{From the displacements.}
\begin{enumerate}
\item[(iii)] Compute $\kappa_4(t)$ and fit $\kappa_4=c_0+c_1t+c_2t^2$ over the same windows, or, when $\kappa_4>0$ is resolved, examine its local exponent $p_4=\dd\ln\kappa_4/\dd\ln t$. Independent events, such as strong collisions or Poisson hops, give $p_4\to1$ and a vanishing quadratic term. A fixed spread of diffusivities $D_i$ among particles, each diffusing normally, gives instead $\kappa_4=12\,\operatorname{Var}(D_i)\,t^2$, so that $p_4\to2$.
\item[(iv)] When $p_4\approx1$, form $R=\theta c_1/(24D_{\rm eff}^3)$, which is Eq.~\eqref{eq:R} written with the slope $c_1$: $R\approx1$ for friction with strong collisions, $R\approx0$ for weak collisions, and $R\gg1$ for hopping.
\item[(v)] If $R\gg1$, estimate the hop length, $\ell_{\rm eff}=[c_1/(2D_{\rm eff})]^{1/2}$, and check that it does not depend on the fitting window. A diffusivity that fluctuates in time with a finite correlation time can also give $p_4\to1$ and $R\gg1$; a positive $T_c$ and a hop length that matches a structural length of the system support hopping. Independent Gaussian localization noise does not change $\kappa_4$, although it increases the uncertainty of its estimate.
\end{enumerate}

\emph{With independent information.}
\begin{enumerate}
\item[(vi)] If the bare diffusivity $D=\kB T/\xi$ is known and the fine wells are assumed sinusoidal, the two MSD parameters give the barrier and the period in the overdamped limit: $D_{\rm eff}/D=I_0(\beta\Delta U'/2)^{-2}$ gives the barrier, and $T_c=(\ell'^2/D)\,F(\beta\Delta U')$ then gives the period. The function $F$ follows from a single integral, because in the overdamped limit $T_c=\operatorname{Var}_{\rm eq}(\chi)/D'$ exactly, where $\chi(q)$ is the periodic function for which $q+\chi(q)$ evolves without drift, $\dd\chi/\dd q=e^{\beta U}/\avg{e^{\beta U}}-1$ (Supplementary Sec.~S8 and Table~S2). This period can be compared with $\ell_{\rm eff}$ from step (v).
\end{enumerate}

Table~\ref{tab:diag} summarizes how to interpret the results. Within the mechanisms considered here, the strongest evidence for unresolved fine-scale metastability combines three findings: $T_c>0$; $R\gg1$ with $p_4\approx1$; and a hop length that does not depend on the fitting window and agrees with the period from step (vi) or with a structural length. Section~\ref{subsec:colloids} applies these steps to colloids.

\begin{table}[t]
\caption{Interpretation of the long-time diagnostics of Sec.~\ref{subsubsec:procedure}, assuming stationary diffusion and controlled measurement noise. The parameter $J$, Eq.~\eqref{eq:J}, requires only the MSD; $R$ and $p_4$ require the individual displacements.}
\label{tab:diag}
\begin{ruledtabular}
\begin{tabular}{lll}
MSD intercept & Fourth cumulant & Interpretation within the models considered\\
\hline
$J\approx-1$ & $R\approx0$ & homogeneous diffusion, weak collisions\\
$J\approx-1$ & $R\approx1$ & homogeneous diffusion, strong collisions\\
$J>0$ & $R\gg1$, $p_4\approx1$ & consistent with fine-scale caging and hopping\\
$J>0$ & $R\approx0$ & restoring forces or a Gaussian bath with memory\\
$J<0$ & $R\gg1$ & weak barriers with strong inertia, or another non-Gaussian mechanism\\
any & $p_4\approx2$ & a static spread of diffusivities\\
\end{tabular}
\end{ruledtabular}
\end{table}

\begin{figure*}[t]
\includegraphics[width=\textwidth]{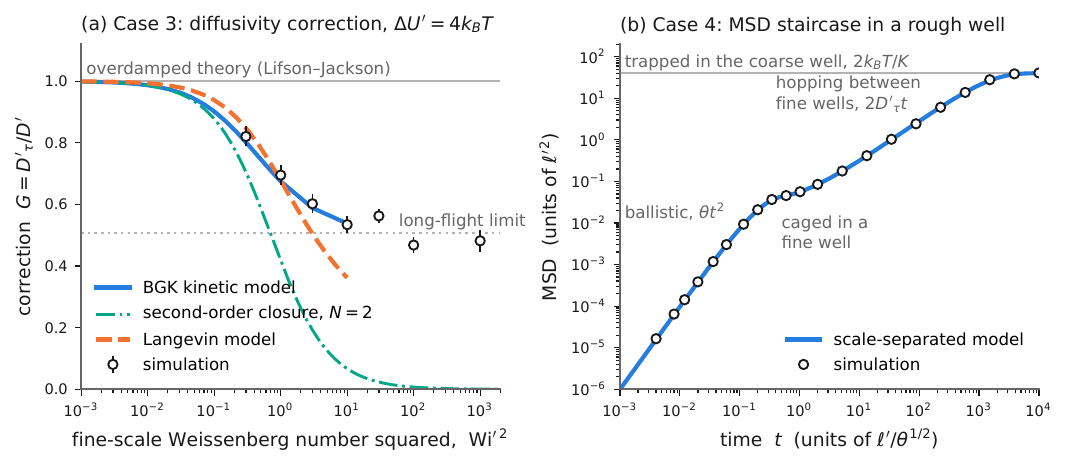}
\caption{Fine-scale metastable states. (a) Case 3: relaxation-time correction $G=D'_\tau/D'$ to the overdamped (Lifson--Jackson) diffusivity for fine wells of barrier $4\kB T$, as a function of $\Wi'^2$ [Eq.~\eqref{eq:wi}]. BGK hierarchy (solid), its second-order truncation, Eq.~\eqref{eq:d2} (dash-dotted), Langevin dynamics with the same $D$ (dashed), KMC simulations (circles), and the long-flight limit, Eq.~\eqref{eq:ginf} (dotted). The hierarchy curves end at $\Wi'^2=10$, beyond which the BGK hierarchy converges slowly (Table~\ref{tab:conv}). (b) Case 4: MSD in a harmonic well with superimposed fine wells ($\beta\Delta U'=4$, $\Wi'=1$, $K=0.05\,\kB T/\ell'^2$). The scale-separated approximation, Eq.~\eqref{eq:stair}, based on the hierarchy solution for the fine wells, agrees with KMC simulations over all four regimes.}
\label{fig:rough}
\end{figure*}

\begin{figure}[t]
\includegraphics[width=0.62\textwidth]{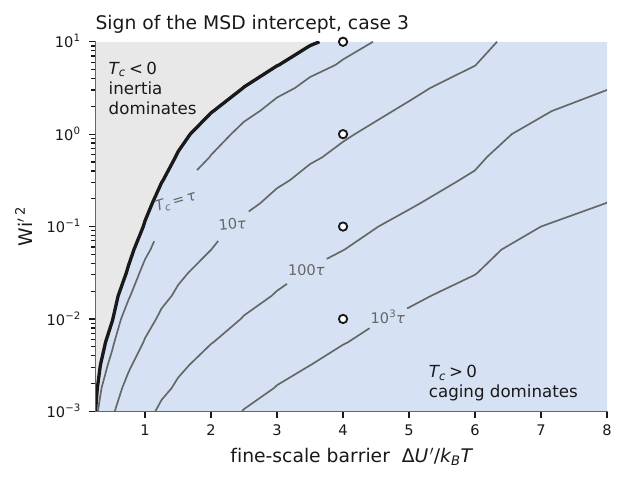}
\caption{Sign of the long-time MSD intercept $T_c$ on a rough landscape (case 3), computed from the hierarchy with strong collisions, as a function of the fine-scale barrier and $\Wi'^2$. The black line marks $T_c=0$: to its left, momentum persistence dominates ($T_c<0$, gray); to its right, caging dominates ($T_c>0$, blue). Gray lines mark $T_c/\tau=1$, 10, 100, and $10^3$, and circles mark the four values quoted in Sec.~\ref{subsec:intercept}. The grid comprises 14 barrier heights and 17 values of $\Wi'^2$ ($P=48$, $N\le1280$); for $\Wi'^2\ge5$, $T_c$ is converged to within about $0.03\,\tau$.}
\label{fig:tcmap}
\end{figure}

\begin{figure*}[t]
\includegraphics[width=\textwidth]{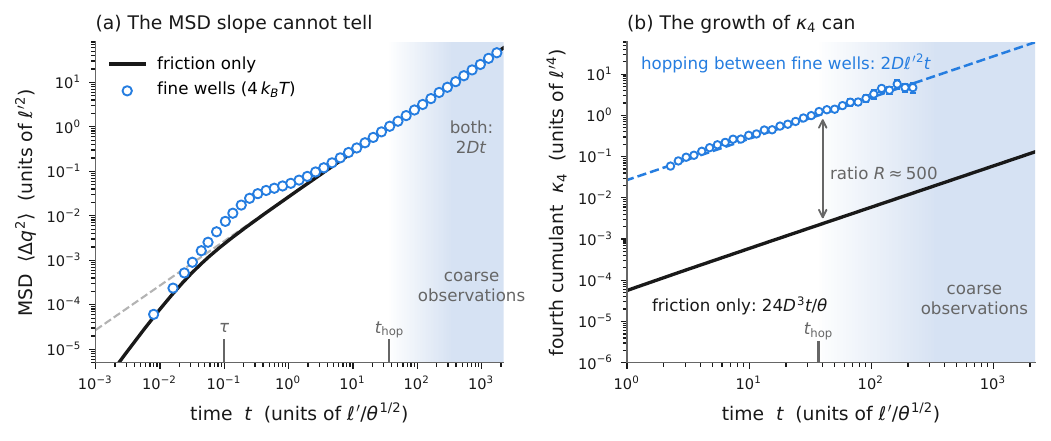}
\caption{Case 3: distinguishing friction from fine-scale caging with coarse observations, which resolve only times longer than the hop time $t_{\rm hop}=\ell'^2/(2D_{\rm eff})$, when displacements exceed the fine-well period $\ell'$; the shading darkens from $t_{\rm hop}$ to $10\,t_{\rm hop}$. (a) MSD for fine wells of $4\,\kB T$ (circles, simulations with strong collisions, $\tau=0.1$) and for friction alone with the same long-time diffusivity $D_{\rm eff}$ [line, Eq.~\eqref{eq:msd}]; within the shaded window both follow $2D_{\rm eff}t$. (b) Fourth cumulant of the displacement for the same two cases. Hopping between fine wells makes $\kappa_4$ grow as $2D_{\rm eff}\ell'^2t$ (dashed), about 500 times faster than for friction alone, $24D_{\rm eff}^3t/\theta$ (solid, exact). Error bars are standard errors over 20 blocks of trajectories. Independent Gaussian localization noise shifts the MSD but leaves $\kappa_4$ unchanged. Lengths are in units of $\ell'$ and times in units of $\ell'/\sqrt{\theta}$.}
\label{fig:coarse}
\end{figure*}

\section{Case 4: Harmonic Confinement with Fine-Scale Metastability}\label{sec:roughwell}

\subsection{Recovery of the Zwanzig and dual-scale theories}

Zwanzig~\cite{zwanzig1988} considered a smooth potential $U_0$ with a superimposed fine-scale potential $u'$ and proposed that, on scales much larger than the fine period, the particle obeys a Smoluchowski equation in $U_0$ with the effective diffusivity $D^*=D/(\avg{e^{\beta u'}}\avg{e^{-\beta u'}})$. In case 4, $U_0=Kq^2/2$ and $u'$ is the fine sinusoid of Eq.~\eqref{eq:pot}, so $D^*=D/I_0(\beta\Delta U'/2)^2$ is the Lifson--Jackson value of Eq.~\eqref{eq:lj}, and the mean position relaxes as $\exp(-D^*Kt/\kB T)$. The dual-scale theory~\cite{colosqui2019}, which predicts the dynamic-to-kinetic crossovers discussed in the Introduction~\cite{nandyala2025dynamic}, obtains this relaxation from Kramers rates for hops between fine wells tilted by the coarse force. Without the coarse sinusoidal term included in Ref.~\cite{colosqui2019}, its effective diffusivity [their Eq.~(5)] is
\begin{equation}
D'_{\rm Kr}=D\,\frac{\sqrt{\phi^2-1}}{\pi}\,\frac{\ell'}{L'}\,\exp\!\Big(-\frac{\Delta U'}{\kB T}-\frac{\ell'}{4L'}\Big),\qquad \phi=\frac{2\pi^2\Delta U'}{K\ell'^2},\qquad L'=\frac{2\kB T}{K\ell'} ,
\label{eq:dkr}
\end{equation}
which reduces to $\pi\beta\Delta U'\,e^{-\beta\Delta U'}D$, the high-barrier limit of $D^*$, as $K\to0$.

The hierarchy recovers both results when it is combined with the scale-separated approximation, Eq.~\eqref{eq:stair} below. At times long compared with the hop time, the case-3 MSD is $2D'_\tau(t+T_c)$, and Eq.~\eqref{eq:stair} becomes $\avg{\Delta q^2}=(2\kB T/K)\{1-\exp[-(t+T_c)/t_K]\}$ with $t_K=\kB T/(KD'_\tau)$. This is overdamped motion in $U_0$ with diffusivity $D'_\tau$, shifted in time by the intercept $T_c$ of Sec.~\ref{subsec:intercept}; for $\tau\to0$, $D'_\tau=D^*$.

Numerically, the effective diffusivity $D_{\rm eig}$ obtained from the slowest relaxation rate of the Smoluchowski equation in the full potential of Eq.~\eqref{eq:pot} (Appendix~\ref{app:numerics}) lies within 0.15\% of $D^*$ for $K\ell'^2/\kB T=0.05$ and within 1.3\% for $K\ell'^2/\kB T=0.5$ (barriers of 2--10.7~$\kB T$), whereas Eq.~\eqref{eq:dkr} is 5--36\% too high for $K\ell'^2/\kB T=0.05$ because of its high-barrier approximation. A finite relaxation time lowers the effective diffusivity below both estimates: for $\beta\Delta U'=4$ and $\Wi'=1$, fitting the approach of the simulated MSD to its plateau [Fig.~\ref{fig:rough}(b)] gives $0.0146$--$0.0152\,\sqrt{\theta}\ell'$, depending on the time window, compared with $D'_\tau=0.0146\,\sqrt{\theta}\ell'$ from the hierarchy and $D^*=0.0217\,\sqrt{\theta}\ell'$.

\subsection{Four successive MSD regimes}\label{subsec:staircase}

When the relevant time scales are well separated, the MSD climbs a four-step staircase [Fig.~\ref{fig:rough}(b)]:
\begin{enumerate}
\item ballistic motion, $\avg{\Delta q^2}=\theta t^2$, for $t\ll\min(\tau,1/\omega')$;
\item caging in one fine well, with a plateau set by the fine-well curvature $K_f=2\pi^2\Delta U'/\ell'^2$ (and damped oscillations inside the well if $\Wi'>1/2$);
\item hopping between fine wells, $\avg{\Delta q^2}\simeq2D'_\tau t$;
\item trapping in the coarse well, with the plateau $2\,\operatorname{Var}_{\rm eq}(q)$ reached after a time of order $t_K=\kB T/(KD'_\tau)$.
\end{enumerate}
When the coarse well spans many fine periods, $\operatorname{Var}_{\rm eq}(q)=\kB T/K$ up to corrections of order $\exp[-2\pi^2\kB T/(K\ell'^2)]$, so the final plateau is $2\kB T/K$. The four regimes are distinct when $t_{\rm cage}\ll t_{\rm hop}\ll t_K$, where $t_{\rm cage}\approx\max(\tau,1/\omega'^2\tau)$ is the relaxation time inside a fine well and $t_{\rm hop}=\ell'^2/(2D'_\tau)$ is the hop time. The first condition requires a barrier of several $\kB T$; the second, since $t_{\rm hop}/t_K=K\ell'^2/(2\kB T)$, requires a coarse well much wider than a fine period.

Under these conditions, the fine and coarse scales can be treated separately. We take the hierarchy MSD for the rough landscape alone (case 3), $\avg{\Delta q^2}_f$ [Eq.~\eqref{eq:msdspec}], and confine it in the coarse well with the scale-separated approximation
\begin{equation}
\avg{\Delta q^2} = \frac{2\kB T}{K}\Big[1-\exp\!\Big(-\frac{K\,\avg{\Delta q^2}_f}{2\kB T}\Big)\Big].
\label{eq:stair}
\end{equation}
Equation~\eqref{eq:stair} is exact for overdamped motion in a smooth harmonic well, and it reduces to $\avg{\Delta q^2}_f$ at early times. It is not an exact solution of the hierarchy: even without fine wells, it gives the $t^4$ coefficient $\theta(\tau^{-2}-3\omega_K^2)/12$ instead of the exact $\theta(\tau^{-2}-\omega_K^2)/12$ of Eq.~\eqref{eq:harm}, so it also requires $\Wi_K\ll1$. Figure~\ref{fig:rough}(b) uses $\beta\Delta U'=4$, $\Wi'=1$, and $K=0.05\,\kB T/\ell'^2$, so that $\Wi_K=0.025$, $t_{\rm cage}\approx\tau=0.11$, $t_{\rm hop}=34$, and $t_K=1.4\times10^3$ in units of $\ell'/\sqrt{\theta}$. The hierarchy ($N=40$) gives $G=0.672$, within 0.5\% of its converged value, and $D'_\tau=0.0146\,\sqrt{\theta}\ell'$. Equation~\eqref{eq:stair} matches simulations of 4000 trajectories over seven decades of time, with a median deviation of 1.5\% (within sampling error) and a maximum deviation of 8\%. A more demanding test uses a barrier of $2\,\kB T$ and a coarse well four times stiffer ($K=0.2\,\kB T/\ell'^2$, $\Wi'=1$, $\Wi_K=0.071$), for which the hop time, $6.4\,\ell'/\sqrt{\theta}$, and the coarse-well time, $t_K=64\,\ell'/\sqrt{\theta}$, differ by only a factor of 10. Equation~\eqref{eq:stair} again matches the simulations within sampling error, with a median deviation of 0.7\% and a maximum deviation of 3.4\% (Fig.~S2 of the Supplementary Material~\cite{supp}).

\paragraph*{Reading the staircase.} Conversely, an MSD that resolves all four regimes reveals the hidden parameters. For a stationary BGK process in any smooth potential, $\avg{\Delta q^2}=\theta t^2-\theta t^3/(3\tau)+O(t^4)$, so the first two terms give $\theta$ and $\tau$ independently of the potential; only the $t^4$ term, which ends the ballistic regime, depends on the curvature of the wells. Treating the fine well as harmonic, the cage plateau gives $K_f$ and hence $\Delta U'/\ell'^2$, the slope of the hopping regime gives $D'_\tau$, and the final plateau gives $K$. A mean trajectory, or an MSD sampled only at long times, gives only $D'_\tau$ and $K$. Between the onset of hopping and the time $t_K$, case 4 behaves like case 3, so the intercept and the friction-versus-caging tests of Secs.~\ref{subsec:intercept} and~\ref{subsec:a2caging} apply within this window.
\section{Comparison with published data}\label{sec:data}

We distinguish three types of assessment: recovery of known results at a finite truncation order or in a limit (Table~\ref{tab:recover}), verification against simulations of the same stochastic process (Secs.~\ref{sec:free}--\ref{sec:roughwell}), and validation against independent experiments and molecular dynamics simulations (this section). The published data cover capillary rise (cases 1, 2, and 4), underdamped wells (case 2), lithium ions in a glassy electrolyte interphase, and colloids in a periodic light field (case 3); Table~\ref{tab:verify} summarizes the outcome.

\begin{table*}[t]
\caption{Classical diffusion models recovered from the BGK moment hierarchy at specific truncation orders or in appropriate limits.}
\label{tab:recover}
\small
\begin{ruledtabular}
\begin{tabular}{p{4.4cm}p{4.6cm}cp{4.4cm}}
Earlier model & MSD or mean result & Case & Where it appears in the hierarchy\\
\hline
Einstein / Fick & $2Dt$ & 1 & $\tau\to0$ at fixed $D$\\
Ornstein--F\"urth~\cite{uhlenbeck1930} & Eq.~\eqref{eq:msd} & 1 & every order $N\ge1$ (exact)\\
Telegraph equation, persistent random walk~\cite{goldstein1951,kac1974} & Eq.~\eqref{eq:msd}; $\alpha_2<0$ & 1 & $N=1$, Eq.~\eqref{eq:N1}\\
Drude relaxation & $D(\omega)=D/(1-i\omega\tau)$ & 1 & every $N\ge1$ (exact)\\
Bosanquet~\cite{bosanquet1923}, inertial capillarity~\cite{quere1997}, Washburn~\cite{washburn1921} & $h^2=2D_W[t-\tau_B(1-e^{-t/\tau_B})]$ & 1 & Eq.~\eqref{eq:msd} with $D\to D_W$, $\tau\to\tau_B$\\
Harmonically bound Brownian particle~\cite{uhlenbeck1930,chandrasekhar1943} & Eq.~\eqref{eq:harm}; oscillation for $\Wi_K>1/2$ & 2 & first moment closes for every $N$ (exact)\\
Smoluchowski relaxation in a well~\cite{chandrasekhar1943} & single exponential, rate $DK/\kB T$ & 2 & $\tau\to0$ of Eq.~\eqref{eq:harm}\\
Lifson--Jackson~\cite{lifson1962} & Eq.~\eqref{eq:lj} & 3 & $N=1$ cell problem (exact)\\
Zwanzig rough potential~\cite{zwanzig1988} & Smoluchowski in $Kq^2/2$ with $D^*=D/I_0(\beta\Delta U'/2)^2$ & 4 & $\tau\to0$ with scale separation in Eq.~\eqref{eq:stair}\\
Dual-scale theory~\cite{colosqui2019} & Eq.~\eqref{eq:dkr}; relaxation at rate $D'_{\rm Kr}K/\kB T$ & 4 & high-barrier, scale-separated overdamped limit\\
\end{tabular}
\end{ruledtabular}
\end{table*}

\subsection{Capillary rise: inertial, viscous, and activated regimes}\label{subsec:capillary}

The height $h$ of a liquid column rising in a tube of radius $R_c$ behaves as a single coordinate with mass $\rho_\ell\pi R_c^2h$ and viscous friction coefficient $8\pi\mu h$, where $\rho_\ell$ and $\mu$ are the density and viscosity of the liquid. Their ratio, $\tau_B=\rho_\ell R_c^2/(8\mu)$, does not depend on $h$ and plays the role of the relaxation time. Without gravity, the Bosanquet equation for $X=h^2$ has the same form as the telegraph-order equation for the MSD, with $D\to D_W=\gamma R_c\cos\vartheta/(4\mu)$ and $\tau\to\tau_B$, where $\gamma$ is the surface tension and $\vartheta$ the contact angle~\cite{bosanquet1923,quere1997}. Its solution is the case-1 result $h^2=2D_W[t-\tau_B(1-e^{-t/\tau_B})]$: inertial rise for $t\ll\tau_B$, followed by Washburn's law $h\propto t^{1/2}$. Gravity adds a harmonic well of stiffness $K=\rho_\ell g\pi R_c^2$ centered at the Jurin height $h_{\rm eq}$, so that near $h_{\rm eq}$ the column height is a case-2 coordinate with $\omega_K^2=g/h_{\rm eq}$ and $\Wi_K=(g/h_{\rm eq})^{1/2}\tau_B$. Finally, nanoscale surface topography pins the contact line in fine wells, which turns the final approach to equilibrium into a case-4 problem~\cite{colosqui2019,zhao2023}, as in droplet spreading~\cite{jose2018physical}, wetting of terraced surfaces~\cite{colosqui2015}, and capillary drainage~\cite{colosqui2016}.

\begin{figure*}[t]
\includegraphics[width=\textwidth]{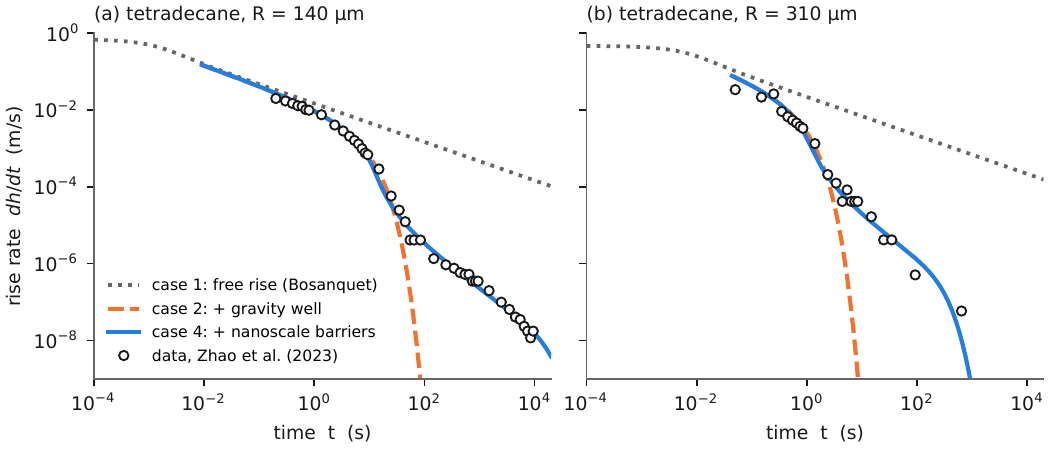}
\caption{Capillary rise of tetradecane in glass tubes of radius (a) 140~$\mu$m and (b) 310~$\mu$m: data of Zhao \emph{et al.}~\cite{zhao2023} (circles) and cases 1, 2, and 4 of the model with the liquid properties and barrier parameters reported in that work. Case 1: free rise described by the Bosanquet equation (inertial, then Washburn regime). Case 2: rise in the gravitational well (Lucas--Washburn with gravity). Case 4: the gravitational well plus nanoscale pinning barriers (dual-scale theory in its overdamped limit). Each successive case describes a later stage of the rise.}
\label{fig:capillary}
\end{figure*}

Zhao \emph{et al.}~\cite{zhao2023} measured the rise of three alkanes in glass tubes of radius $R_c=140$ and $310~\mu$m. After the Washburn regime, the rise rate falls below the Lucas--Washburn prediction by orders of magnitude and decays slowly for hours. Figure~\ref{fig:capillary} compares their tetradecane data with cases 1, 2, and 4, using their liquid properties, Jurin heights, and the defect areas and barriers listed in their Table~1 ($\Delta U'=10.7$ and $8.7\,\kB T$), with no fitted parameters. Case 1 describes the data up to $t\approx1$~s. Case 2 (Lucas--Washburn with gravity) follows the approach to the Jurin height until about 30~s for $R_c=140~\mu$m and 3~s for $R_c=310~\mu$m, and then deviates from the data. Case 4 captures the slow approach for more than two further decades of time, up to the end of the measurements.

Across the six data sets, the root-mean-square (RMS) error in $\log_{10}(\dd h/\dd t)$ is 2.0--3.1 decades for Lucas--Washburn with gravity. Replacing the pinning barriers by a contact-line friction coefficient fitted to each data set reduces it to 0.85--1.7 decades. Case 4 gives 0.12--0.39 decades with the published parameters and 0.08--0.25 decades after the defect area and barrier are refitted. For the two tubes in Fig.~\ref{fig:capillary}, $\tau_B=0.9$ and 4.4~ms and $\Wi_K=0.013$ and 0.092. The approach to equilibrium is therefore strongly overdamped, as observed, and the inertial regime of case 1 ($t\lesssim\tau_B$) ends before the first data point.

\paragraph*{Local versus collective motion.} If a fine-scale hop moved the whole column, its mass, its relaxation time $\tau_B$, and the sub-picometer column displacement per defect ($\ell'=0.1$ and 0.03~pm) would give $\Wi'\sim3\times10^3$, deep in the long-flight regime. The observed kinetics instead agree with an overdamped hop rate. A contact-line hop is a local event with its own, much shorter relaxation time, so for menisci the fine scale of case 4 should be treated as overdamped or given a separate relaxation time $\tau'\ll\tau_B$. Moreover, the analogy between the Bosanquet equation and the telegraph-order MSD equation is only formal, because the column height is a deterministic coordinate, not a Brownian displacement. These data therefore support the overdamped dual-scale description of the fine scale but do not test the relaxation-time correction of Eq.~\eqref{eq:d2}.

\subsection{Underdamped relaxation in energy wells}\label{subsec:underdamped}

Table~\ref{tab:checks} compares case 2 with values reported for systems above and below the oscillation threshold. Because digitized time series were not available for these experiments, we compare with the values reported in each paper.

Li \emph{et al.}~\cite{li2010} trapped a 3~$\mu$m silica bead in air and resolved its ballistic motion. The reported momentum relaxation times are $\tau=48$ and 147~$\mu$s at 99.8 and 2.75~kPa, with a trap oscillation period of about 320~$\mu$s~\cite{li2013review}; these values give $\Wi_K=0.94$ and 2.9, both above the threshold of 1/2. Their measured MSDs were fitted with the classical theory of the harmonically bound Brownian particle~\cite{li2013review}, which coincides with Eq.~\eqref{eq:harm}, so this comparison is a consistency check rather than an independent test. Equation~\eqref{eq:overshoot} predicts that the MSD overshoots its plateau by 14\% and 58\% at the two pressures. Because a bead in a gas experiences weak collisions, case 2 also predicts $\alpha_2\approx0$ for this experiment.

Qu\'er\'e, Rapha\"el, and Ollitrault~\cite{quere1999} observed oscillations of ether rising in a glass tube ($R_c=689~\mu$m, $h_{\rm eq}=7.3$~mm, $\mu=0.3$~mPa\,s). Linearized about $h_{\rm eq}$, their model is a damped oscillator whose dimensionless damping coefficient is $\Omega=1/\Wi_K$; it is therefore case 2, and their oscillation criterion, $\Omega<2$, is the condition $\Wi_K>1/2$. The reported properties give $\Wi_K=5.2$ and $\Omega=0.19$, in agreement with their estimate $\Omega\approx0.2$, and a small-oscillation period of 0.17~s, compared with 0.18~s, that is, $2\pi$ times their time unit of 28~ms. Two features lie outside case 2. Their best fit requires $\Omega\approx0.3$, which reflects dissipation at the tube entrance in addition to Poiseuille friction, and the height of the first overshoot ($1.3\,h_{\rm eq}$) depends on the growing mass of the column during the rise, which the linear model does not include.

\begin{table*}[t]
\caption{Checks of case 2 against values reported in the literature.}
\label{tab:checks}
\small
\begin{ruledtabular}
\begin{tabular}{p{3.4cm}p{4.4cm}p{4.4cm}p{3.6cm}}
System & Reported values & Model prediction & Agreement\\
\hline
Silica bead in air, optical trap~\cite{li2010,li2013review} & $\tau=48$ and 147~$\mu$s; trap period $\approx320~\mu$s & $\Wi_K=0.94$ and 2.9, both underdamped; MSD = Eq.~\eqref{eq:harm}; overshoot 14\% and 58\% & Consistency check: same theory as Eq.~\eqref{eq:harm}\\
Ether in a tube of radius 689~$\mu$m~\cite{quere1999} & oscillations; $\Omega\approx0.2$ from properties, 0.3 from fit; first maximum $1.3\,h_{\rm eq}$ & $\Wi_K=5.2$, $\Omega=0.19$; period 0.17~s & Full for criterion and period; partial for damping and first maximum\\
Alkanes in 140 and 310~$\mu$m tubes~\cite{zhao2023} & monotonic approach to $h_{\rm eq}$ & $\Wi_K=0.013$ and 0.092: overdamped & Full\\
\end{tabular}
\end{ruledtabular}
\end{table*}

\subsection{Lithium ions in a glassy electrolyte interphase}\label{subsec:ions}

Ion transport in condensed phases is an example of case 3: neighboring atoms transiently confine the ion on subpicosecond time scales. Solvation layers create similar metastable states for nanoparticles near a wall~\cite{singletary2024kinetic,singletary2024surface}. Muralidharan \emph{et al.}~\cite{muralidharan2018sei} simulated Li$^+$ in amorphous dilithium ethylene dicarbonate (Li$_2$EDC), a major component of the solid electrolyte interphase in lithium-ion batteries, at 333, 500, and 700~K. Their MSD shows ballistic motion, a trapped regime that lasts up to nanoseconds, and the onset of diffusion, and their non-Gaussian parameter peaks at the end of the trapped regime. We model the ion in a cubic array of cages, $U=\sum_{i=1}^{3}(\Delta U'/2)\cos(2\pi x_i/\ell')$, with strong collisions. Because the potential is separable and each collision redraws the full velocity vector, each coordinate follows the one-dimensional process of Sec.~\ref{sec:rough}, and the MSD is three times the hierarchy result (Appendix~\ref{app:li}).

\paragraph*{Ballistic regime.} With the bare Li mass and no fitting, the ballistic MSD $3\kB Tt^2/m$ agrees with the simulated MSD within 11\% for $t\le10$~fs at all three temperatures.

\begin{figure*}[t]
\includegraphics[width=\textwidth]{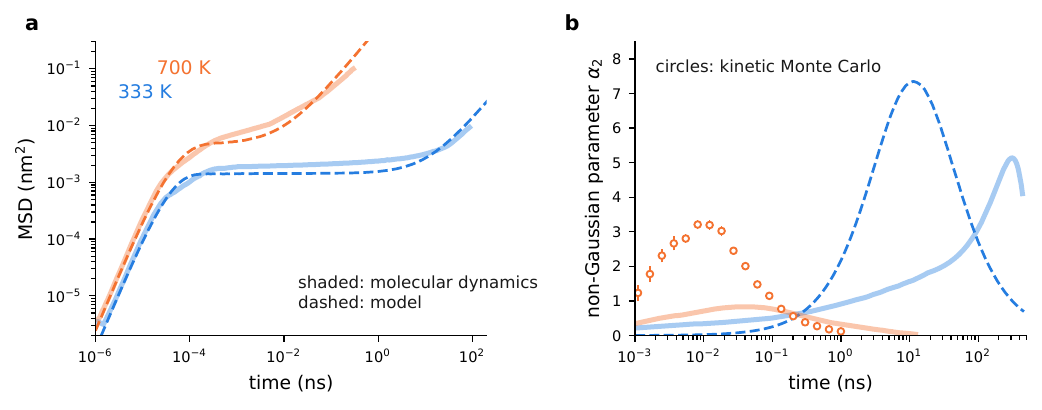}
\caption{Li$^+$ in amorphous Li$_2$EDC at 333~K (blue) and 700~K (orange): molecular dynamics of Muralidharan \emph{et al.}~\cite{muralidharan2018sei} (shaded lines) and case 3 with strong collisions in a cubic array of sinusoidal cages (dashed lines); 500~K is shown in Fig.~S4. (a) MSD. At each temperature, $\tau$ and the cage stiffness $K_f$ are fitted to the first 0.3~ps, and the period $\ell'$ to the whole curve. (b) Non-Gaussian parameter predicted from the same parameters: KMC simulations of the three-dimensional model at 700~K (circles; error bars are standard errors over 20 blocks) and the independent-hop estimate at 333~K (dashed, Appendix~\ref{app:li}), shown from 1~ps onward.}
\label{fig:ions}
\end{figure*}

\paragraph*{Caging and hopping.} Fitting the harmonic MSD of Eq.~\eqref{eq:harm} (summed over three coordinates, with $K$ replaced by $K_f$) to the first 0.3~ps gives the relaxation time and the cage stiffness $K_f=2\pi^2\Delta U'/\ell'^2$: $\tau\approx12$~fs at all three temperatures, and $K_f=20.8$, 18.5, and 14.2~N/m at 333, 500, and 700~K (Table~\ref{tab:li}). The cage is therefore close to critical damping ($\Wi'=0.44$--0.50). Fitting the whole MSD then gives the period, $\ell'=2.64$, 3.04, and 3.22~\AA, and hence the barrier, $\Delta U'=K_f\ell'^2/(2\pi^2)=0.46$, 0.54, and 0.46~eV. Although fitted separately at each temperature, the barriers differ by at most 18\%, as expected for a single activated process. With these parameters, the model follows the simulated MSD over eight decades in time, with RMS errors of 0.13, 0.17, and 0.11 decades [Fig.~\ref{fig:ions}(a) and Fig.~S4]. The largest misfit, up to 0.29 decades at 500~K, lies in the trapped regime: the simulated MSD grows gradually over three decades in time, whereas the model MSD stays flat until hops begin. A stricter test imposes a single barrier, 0.49~eV (the mean of the three fitted values), and $\tau=12$~fs at all temperatures, with the period taken from the fitted cage stiffness, $\ell'=(2\pi^2\Delta U'/K_f)^{1/2}$. This shared-barrier model gives RMS errors of 0.17, 0.28, and 0.13 decades (compared with 0.11--0.17 decades for the separate fits) and diffusion coefficients that differ from the separately fitted ones by factors of 0.38, 3.0, and 0.70.

\paragraph*{Sign of the MSD intercept.} At the end of the simulated window, the logarithmic slope of the MSD is 0.7--0.8 at all three temperatures. A positive $T_c$ gives a slope $t/(t+T_c)<1$ and places the MSD above the line $2D'_\tau t$, so this slope is consistent with a positive intercept. It does not prove one, however, because a transient subdiffusive regime would give the same slope. The fitted model predicts $T_c=11$~ns, 0.53~ns, and 9.2~ps at 333, 500, and 700~K, all positive and far from the friction-only value $-\tau=-12$~fs.

\paragraph*{Limitations of a static cage.} The same parameters predict the non-Gaussian parameter without further fitting. KMC simulations of the three-dimensional model (Appendix~\ref{app:li}) give a maximum $\alpha_2$ of 5.5 at 0.69~ns at 500~K and 3.4 at 10~ps at 700~K, compared with 2.9 at 8.8~ns and 0.83 at 44~ps in the molecular dynamics simulations [Fig.~\ref{fig:ions}(b) and Fig.~S4]. The predicted peak is thus 1.9--4.0 times too high and 4.4--13 times too early. Shared collision times correlate the three coordinates, but this correlation contributes at most 3\% of the peak, so the discrepancy is not an artifact of the independent-hop estimate used at 333~K, where the simulated window is too long for KMC (Appendix~\ref{app:li}); that estimate gives a peak 1.4 times too high and 27 times too early.

At 333~K, the model also interprets the late rise of the MSD as long-range hopping. The resulting diffusion coefficient, $2.1\times10^{-10}$~cm$^2$/s, is about 200 times the value of $10^{-12}$~cm$^2$/s that Muralidharan \emph{et al.} extrapolated from higher temperatures, so the good MSD fit at this temperature, which mostly reflects ballistic and trapped motion, does not validate the long-time diffusivity. In the molecular dynamics, the early growth of the trapped MSD is nearly Gaussian and the hops come later, whereas a static landscape attributes all growth beyond the cage plateau to hops. The velocity autocorrelation function (VACF) shows the same discrepancy: the fitted cage (186--225~cm$^{-1}$, near critical damping) gives a first VACF minimum of $-0.11$ to $-0.13$, whereas the simulated VACF oscillates, with first minima of $-0.28$ to $-0.39$ and vibrational bands near 400 and 700~cm$^{-1}$~\cite{muralidharan2018sei}. We attribute these differences partly to motion of the cage with the glassy matrix, which a static landscape can represent only through a softer effective cage; a distribution of barrier heights, cooperative hopping, or correlated residence times could have a similar effect. Muralidharan \emph{et al.} likewise found that a simple Einstein model of the trapped ion fails~\cite{muralidharan2018sei}. The static landscape therefore captures the sequence of MSD regimes and predicts a positive intercept, but not the timing of the non-Gaussian peak or the vibrational bands; the sign of the intercept remains to be confirmed from a longer diffusive regime.

\begin{table}[t]
\caption{Case-3 parameters fitted to the Li$^+$ MSD in Li$_2$EDC~\cite{muralidharan2018sei}, and the quantities they predict. The diffusion coefficient $D'_\tau$ at 333~K is about 200 times the value extrapolated from higher temperatures in Ref.~\cite{muralidharan2018sei} and is not validated by the fit.}
\label{tab:li}
\small
\begin{ruledtabular}
\begin{tabular}{lccc}
 & 333~K & 500~K & 700~K\\
\hline
$\tau$ (fs) & 11.7 & 12.0 & 12.6\\
$K_f$ (N/m) & 20.8 & 18.5 & 14.2\\
$\ell'$ (\AA) & 2.64 & 3.04 & 3.22\\
$\Delta U'$ (eV) & 0.458 & 0.540 & 0.465\\
$\Delta U'/\kB T$ & 16.0 & 12.5 & 7.7\\
$\Wi'^2$ & 0.25 & 0.23 & 0.19\\
$D'_\tau$ (cm$^2$/s) & $2.1\times10^{-10}$ & $7.7\times10^{-9}$ & $8.7\times10^{-7}$\\
$T_c$ & 11~ns & 0.53~ns & 9.2~ps\\
RMS error in $\log_{10}$ MSD & 0.13 & 0.17 & 0.11\\
\end{tabular}
\end{ruledtabular}
\end{table}

\subsection{Colloids in a periodic light field}\label{subsec:colloids}

Rusch \emph{et al.}~\cite{rusch2025} tracked polystyrene colloids of radius 1.5~$\mu$m in the one-dimensional light field $U(x)=U_1\cos(2\pi x/L)$ created by two interfering laser beams, with $L=4.15~\mu$m, recording trajectories at 25~Hz for 2~h. They reported the MSD, the time-dependent diffusivity $D(t)=\frac12\,\dd\avg{\Delta x^2}/\dd t$, and $\alpha_2$ for eight amplitudes from $U_1=0.49$ to $4.46\,\kB T$ (their Fig.~6). This system is case 3 with $\ell'=L$ and $\Delta U'=2U_1$. With the measured free diffusivity $D=0.050~\mu$m$^2$/s, the momentum relaxation time $mD/\kB T$ is below 1~$\mu$s, so $\Wi'^2<10^{-6}$ and the relaxation-time correction of Eq.~\eqref{eq:d2} is below $10^{-5}$. The experiment therefore probes the overdamped limit: it tests caging, hopping, the intercept, and the fourth-cumulant diagnostic, but not inertia. We evaluate the model with the published values of $D$, $L$, and $U_1$ and no additional adjustable parameters. The moments $\avg{\Delta x^2}$ and $\avg{\Delta x^4}$ are computed exactly from the Smoluchowski equation for the periodic potential with a Bloch-wave expansion (Supplementary Sec.~S7), and the resulting curves coincide with the theoretical curves of Ref.~\cite{rusch2025} for all eight amplitudes. Because Rusch \emph{et al.} calibrated $U_1$ with the measured long-time diffusivity and the long-time limit of the scattering function, the long-time diffusivity $D'$ is not an independent test; the transient MSD, $\alpha_2$, the intercept, and the hop length are.

\begin{figure*}[t]
\includegraphics[width=\textwidth]{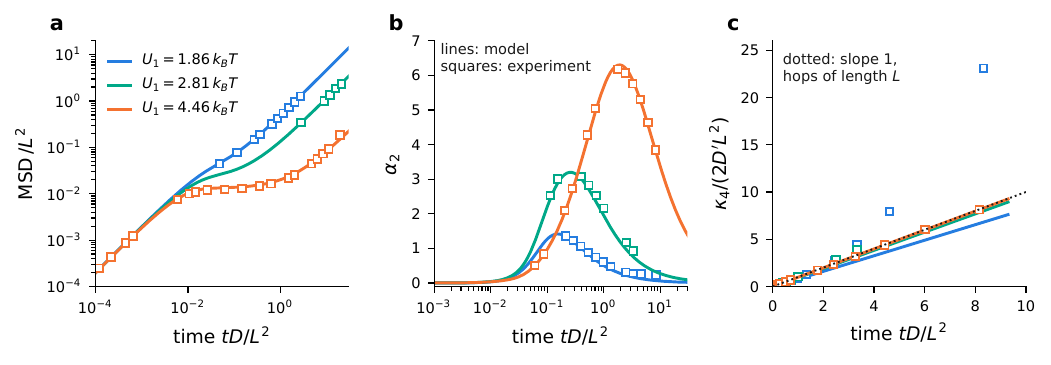}
\caption{Colloids in a periodic light field: experiments of Rusch \emph{et al.}~\cite{rusch2025} (squares, read from their Fig.~6) and case 3 in its overdamped limit (lines; no additional adjustable parameters) for $U_1=1.86$, 2.81, and $4.46\,\kB T$, that is, barriers of 3.7, 5.6, and $8.9\,\kB T$. Times are in units of $L^2/D=344$~s and lengths in units of $L=4.15~\mu$m. (a) MSD. (b) Non-Gaussian parameter. (c) Fourth cumulant, $3\alpha_2\avg{\Delta x^2}^2$, computed with the measured $\alpha_2$ and the model MSD and normalized as $D\kappa_4/(2D'L^4)$; the dotted line of unit slope corresponds to independent hops of length $L$ at Poisson-distributed times. Only the experimental points that could be located unambiguously in the published raster figure are shown.}
\label{fig:colloids}
\end{figure*}

We compare the model with the experimental points that could be located unambiguously in the published figure for three amplitudes, $U_1=1.86$, 2.81, and $4.46\,\kB T$, that is, barriers of 3.7, 5.6, and $8.9\,\kB T$ (Fig.~\ref{fig:colloids}). The MSD [Fig.~\ref{fig:colloids}(a)] shows free diffusion, the cage plateau, and hopping. Of the 34 measured points, 33 lie within 10\% of the model, with a median deviation of 2.7\%; the exception is the last point at $U_1=4.46\,\kB T$, at a lag time equal to 94\% of the duration of the experiment, which lies 23\% above the model. The non-Gaussian parameter [Fig.~\ref{fig:colloids}(b)] peaks when the first particles escape their wells. For $U_1=4.46\,\kB T$, the measured points reach 6.2 near $t=1.8\,L^2/D$, compared with a model peak of 6.3 at $1.9\,L^2/D$, and they follow the model within 0.15 over the whole curve. At the two lower barriers, the peak values agree within 0.12, but after the peak the measured $\alpha_2$ exceeds the model by 0.1--0.2 and decays more slowly.

\paragraph*{Intercept.} The reported $D(t)$ decreases from $D$ toward $D'$ at every amplitude [Fig.~6(b) of Ref.~\cite{rusch2025}], consistent with the positive intercept $T_c=\int_0^\infty[D(t)/D'-1]\,\dd t$ predicted by the model. The model gives $T_c=0.052$, 0.18, and $1.86\,L^2/D$, or 18, 63, and 640~s, for the three amplitudes; at high barriers, $2D'T_c$ approaches the mean-square displacement within a single well. For $U_1=4.46\,\kB T$, a linear fit with a free intercept to the measured MSD for $t=0.5$--$10\,L^2/D$ gives $D'/D=0.0037$ and $T_c=1.5\pm0.6\,L^2/D$, compared with 0.0035 and 1.86 from the model; with $D'$ fixed at its calibrated value, the same points give $T_c=1.74\pm0.07\,L^2/D$. The offset $2D'T_c\approx0.2~\mu$m$^2$ exceeds the offset $2\sigma^2\approx2\times10^{-5}~\mu$m$^2$ due to the 3-nm localization error by four orders of magnitude. At the two lower barriers, the offset $2D'T_c$ cannot be resolved reliably from the digitized figure.

\paragraph*{Hop length from coarse statistics.} Following Sec.~\ref{subsec:a2caging}, the long-time growth of the fourth cumulant gives the hop length, $\ell_{\rm eff}^2=(\dd\kappa_4/\dd t)/(2D')$, without resolving the wells. We compute $\kappa_4=3\alpha_2\avg{\Delta x^2}^2$ from the measured $\alpha_2$ and fit its slope for $t=0.5$--$9\,L^2/D$, after the motion inside the cage has relaxed [Fig.~\ref{fig:colloids}(c)]. For $U_1=4.46\,\kB T$, taking the MSD and $D'$ from the digitized data (interpolated between the measured points and fitted as above) gives $\ell_{\rm eff}=4.13~\mu$m ($\ell_{\rm eff}/L\approx1.00$), compared with the period $L=4.15~\mu$m. Using the model MSD and $D'$ instead gives again $1.00\,L$, and the model itself gives $\ell_{\rm eff}=1.00\,L$ for this amplitude. For the two lower barriers, where too few MSD points could be located in this window, we use the model MSD and $D'$. Because the published data are scaled by $L$ and $L^2/D$, $L$ enters this estimate only as a unit. Although only about 6\% of the particles hop within the fitting window, $\kappa_4$ grows linearly, as expected for independent hops at Poisson-distributed times. At $U_1=2.81\,\kB T$, the estimate is $1.10\,L$, compared with $0.98\,L$ from the model. At $U_1=1.86\,\kB T$, the estimate fails: the measured $\kappa_4$ grows faster than linearly, and its slope gives $1.7\,L$, compared with $0.91\,L$ from the model. The model value is below $L$ because shallow wells do not confine the particle to discrete sites.

\paragraph*{Precision.} The 0.5\% agreement of $\ell_{\rm eff}$ with $L$ at $U_1=4.46\,\kB T$ is closer than these data can support. Reading errors of two pixels in the published figure change $\ell_{\rm eff}$ by $\pm0.05\,L$ (standard deviation over random perturbations), fitting windows that start at 0.3--$2\,L^2/D$ and end at 6--$9\,L^2/D$ give 0.95--$1.02\,L$, and omitting any single point gives 0.97--$1.00\,L$. Moreover, with 400--1500 trajectories of at most 2~h per amplitude~\cite{rusch2025} and a hop rate $2D'/L^2$, the data contain only about 60--220 hops at this amplitude, which limits the precision of $\ell_{\rm eff}$ to 3--7\%. The result therefore demonstrates the diagnostic with published statistics; the deposited trajectories~\cite{rusch2025} would give confidence intervals for both $T_c$ and $\ell_{\rm eff}$ from independent particles.

\paragraph*{Application of the procedure of Sec.~\ref{subsubsec:procedure}.} With the measured $\alpha_2$ at $U_1=4.46\,\kB T$, the local exponent of $\kappa_4$ stays within $p_4=0.97$--1.07 for $t=0.5$--$9\,L^2/D$, and a fit of $c_0+c_1t+c_2t^2$ gives a quadratic term below 2\% of the linear term over the window and $(c_1/2D')^{1/2}=1.00\,L$, as expected for independent hops. At $2.81\,\kB T$, $p_4$ decreases from 1.19 to 1.06. At $1.86\,\kB T$, it rises from 1.2 to 1.8 after $t\approx2\,L^2/D$, consistent with a spread of diffusivities, so the growth of $p_4$ itself flags the amplitude at which the independent-hop interpretation becomes unreliable. The intercept alone gives $J=\theta T_c/D'\approx10^{12}$ at $4.46\,\kB T$: friction alone would produce the measured $D'$ with $T_c=-D'/\theta\approx-0.7$~ns for polystyrene particles of this size. The MSD-based inversion of step (vi) is also consistent with the calibration. With $D=0.050~\mu$m$^2$/s, the fitted value $D'/D=0.0037$ gives a barrier of $8.9\,\kB T$, compared with $8.92\,\kB T$ from the calibration, and $T_c=1.5\pm0.6\,L^2/D$ then gives a period $\ell'=(0.9\pm0.2)\,L$, consistent with the hop length from $\kappa_4$. Given an independent value of $D$ and a sinusoidal potential, the MSD alone thus estimates the period within about 20\%, and the fourth cumulant gives a more precise value. The barrier agreement is only a consistency check, because the original calibration used the long-time diffusivity.

\paragraph*{Limitations of a uniform landscape.} A nonzero $\alpha_2$ at long times indicates a spread of particle diffusivities~\cite{wang2009,chubynsky2014}, which a single landscape does not contain. Rusch \emph{et al.} measured a spatial variation of the amplitude across the field of view, caused by the Gaussian intensity profile of the beams, with a coefficient of variation of 7.8\%, and their particles have a polydispersity of 4\%~\cite{rusch2025}. Averaging the model over amplitudes with this coefficient of variation increases $\alpha_2$ near $t=4\,L^2/D$ by 0.03 at $U_1=1.86\,\kB T$ and by 0.07 at $2.81\,\kB T$, about one quarter and two fifths of the measured excess, respectively (Supplementary Sec.~S7). The hop-length estimate is therefore most reliable when the hopping contribution to $\alpha_2$, which decays as $1/t$, dominates the contribution from heterogeneity, which does not decay, that is, at high barriers and at times not much longer than the hop time.

\subsection{Summary of numerical and experimental comparisons}

Table~\ref{tab:verify} summarizes the principal numerical checks and comparisons: verification against simulations of the same stochastic process (Secs.~\ref{sec:free}--\ref{sec:roughwell}) and validation against the published data discussed above.

\begin{table*}[t]
\caption{Summary of numerical and experimental comparisons. ``Full'' means agreement in every regime covered by the data; ``partial'' means agreement only in some regimes or for some quantities.}
\label{tab:verify}
\small
\begin{ruledtabular}
\begin{tabular}{p{4.6cm}cp{4.8cm}p{4.8cm}}
Test & Case & Key result tested & Outcome\\
\hline
\multicolumn{4}{l}{\emph{Verification: simulations of the same stochastic process}}\\
Kinetic Monte Carlo, free space & 1 & MSD, Eq.~\eqref{eq:msd}; $\alpha_2$, Eq.~\eqref{eq:q4} & Full, within sampling error\\
Kinetic Monte Carlo, harmonic well & 2 & MSD and $\alpha_2$ for $\Wi_K^2=0.1$--10 & Full, within sampling error\\
Kinetic Monte Carlo, periodic potential & 3 & $G$ over five decades of $\Wi'^2$ & Full\\
Kinetic Monte Carlo, multiscale well & 4 & four successive MSD regimes, Eq.~\eqref{eq:stair}, two parameter sets & Full; median deviation 1.5\% and 0.7\%, largest 8\% and 3.4\%\\
Smoluchowski equation, rough well & 4 & Zwanzig $D^*$; Eq.~\eqref{eq:dkr} & $D^*$ within 1.3\%; Eq.~\eqref{eq:dkr} 5--36\% high (2--10.7~$\kB T$)\\
Matrix continued fractions~\cite{ferrando1993strong}, rough landscape & 3 & $D'_\tau$ for strong and weak collisions, $8\,\kB T$ & Full; median deviation 1.5\%, largest 3.6\% (read from the published figure)\\
\multicolumn{4}{l}{\emph{Validation: independent experiments and molecular dynamics}}\\
Capillary rise on nanotopography~\cite{zhao2023} & 1, 2, 4 & successive regimes; slow approach to $h_{\rm eq}$ & Full for 140~$\mu$m (0.12 decades); partial for 310~$\mu$m (0.24 decades, late times)\\
Bead in air~\cite{li2010} & 2 & underdamped MSD & Full (consistency: same theory)\\
Capillary rebounds~\cite{quere1999} & 2 & oscillation criterion and period & Full; damping and first maximum partial\\
Li$^+$ in Li$_2$EDC, MSD~\cite{muralidharan2018sei} & 3 & ballistic start; trapped and hopping regimes, 333--700~K & Ballistic: full, no fit (within 11\%); trapped and hopping: partial, three parameters per temperature, errors 0.11--0.17 decades (0.13--0.28 with one shared barrier); slow growth of the trapped MSD missed; $D'_\tau$ at 333~K not validated\\
Li$^+$ in Li$_2$EDC, $\alpha_2$ and VACF~\cite{muralidharan2018sei} & 3 & sign of $T_c$; peak of $\alpha_2$ (3D kinetic Monte Carlo at 500 and 700~K); cage frequency & Sign of $T_c$: consistent, not established; $\alpha_2$ peak 1.9--4.0 times too high and 4.4--13 times too early at 500--700~K; effective cage softer than the vibrational bands\\
Colloids in a periodic light field~\cite{rusch2025} & 3 (overdamped) & MSD, $\alpha_2$, $T_c$, and hop length from $\kappa_4$, three barriers, no additional fit & MSD: 33 of 34 points within 10\%; at $8.9\,\kB T$, $\alpha_2$ within 0.15, $T_c=(1.5\pm0.6)\,L^2/D$ against $1.86\,L^2/D$, hop length $(1.00\pm0.05)\,L$; partial at lower barriers (excess $\alpha_2$ at long times, flagged by $p_4$)
\end{tabular}
\end{ruledtabular}
\end{table*}

\section{Conclusions}\label{sec:discussion}

Successive truncations of the BGK moment hierarchy recover the classical diffusion models considered here, either exactly at a specific order or in a limit (Table~\ref{tab:recover}). Beyond these models, the hierarchy (i) distinguishes collision mechanisms that give the same MSD but different fourth-order displacement statistics; (ii) gives a closed-form relaxation-time correction for periodic potentials, whose leading term is exact, together with a finite long-flight limit; and (iii), combined with a scale-separated approximation, describes four successive MSD regimes in a coarse well with fine-scale metastability. The long-time MSD intercept and the growth of the fourth cumulant provide complementary tests that distinguish homogeneous friction from fine-scale caging and estimate a hop length.

The comparisons with published data support the overdamped and scale-separated descriptions, whereas direct experimental validation of the predicted collision-dependent displacement statistics and finite-relaxation corrections remains an open objective. Capillary rise on nanoscale topography passes through regimes corresponding to cases 1, 2, and 4 and is described with the published parameters, although the analogy with the BGK model is formal for this deterministic coordinate and the fine scale is treated as overdamped. Optical traps in gas and capillary rebounds agree with the case-2 oscillation criterion and period. For Li$^+$ in a glassy electrolyte interphase, the model reproduces the ballistic regime without fitting and the caged and hopping regimes with three fitted parameters per temperature, but not the gradual growth of the caged MSD, the timing and size of the non-Gaussian peak, or the vibrational bands. For colloids in a periodic light field, the overdamped limit of case 3 describes the MSD and the non-Gaussian parameter without additional adjustable parameters; at the highest barrier, the intercept and the fourth cumulant agree with the predicted offset and the known period, whereas at lower barriers excess non-Gaussianity at long times limits the hop-length estimate.

The two fine-scale parameters, $\Wi'$ and $\Delta U'/\kB T$, control distinct crossovers: $\Wi'$ measures momentum persistence within a fine well, whereas $\Delta U'/\kB T$ controls thermally activated hops between wells~\cite{nandyala2025dynamic}. Figure~\ref{fig:rough}(a) shows how momentum persistence changes the hopping diffusivity, and Fig.~\ref{fig:rough}(b) shows both processes in a single multiscale MSD.

The main limitations of the model are as follows.
\par\emph{(1) Single relaxation time.} Baths with a broad spectrum of relaxation times, such as an unbounded liquid around a colloidal particle, require a memory kernel rather than a single $\tau$~\cite{franosch2011,huang2011}.
\par\emph{(2) Different relaxation times at different scales.} A collective coordinate and a local activated event need not share the same relaxation time. In capillary rise, contact-line hops must be treated as overdamped or given their own short relaxation time $\tau'$ (Sec.~\ref{subsec:capillary}).
\par\emph{(3) Static landscapes.} The landscapes are static, of uniform amplitude, and separable in several dimensions. Collective rearrangements of a glassy matrix enter only through effective parameters (Sec.~\ref{subsec:ions}), and spatial variations of the amplitude, as in a light field with a nonuniform intensity profile, add a heterogeneous contribution to $\alpha_2$ (Sec.~\ref{subsec:colloids}).
\par\emph{(4) Linearized coarse-scale dynamics.} Cases 2 and 4 are applied to capillary rise after linearization about $h_{\rm eq}$, which excludes large-amplitude rebounds and entrance losses~\cite{quere1999}. The scale-separated MSD of Eq.~\eqref{eq:stair} is likewise not an exact solution of the full multiscale problem.
\par\emph{(5) Nonunique diagnostics.} A positive $T_c$ and a large $R$ are not unique signatures of fine wells: a bath with memory can give $T_c>0$, and heterogeneous or fluctuating diffusivities can give $R\gg1$. Identifying fine wells therefore requires additional evidence, such as a stable hop length that matches a known structural length or peaks in the displacement histogram.

Three measurements would directly test the proposed extensions: (i) displacement histograms of tracers in molecular simulations of gases near $t=4\tau$, where the BGK model predicts a maximum $\alpha_2=0.223$ at $t=4.2\tau$ while Langevin dynamics predicts zero; (ii) the four MSD regimes of colloids in a calibrated periodic light field with superimposed harmonic confinement; and (iii) the long-time intercept and fourth displacement cumulant for ions or adsorbed molecules, measured over a sufficiently long diffusive window. Together, these measurements would test whether coarse displacement statistics can identify the microscopic processes that limit diffusion without resolving the fine-scale motion.

\section*{Acknowledgements}
This work was supported as part of the Center for Mesoscale Transport Properties, an Energy Frontier Research Center funded by the U.S. Department of Energy, Office of Science, Basic Energy Sciences via grant no. DE-SC0012673.
N.I. gratefully acknowledges support from the National Science Foundation award CBET 2417797.  
We thank the Institute for Advanced Computational Science at Stony Brook University
for access to the high-performance SeaWulf computing system, which was made possible by grants from the National Science Foundation (awards 1531492 and 2215987) and matching funds from the Empire State Development Division of Science, Technology, and Innovation (NYSTAR) program
(contract C210148).

\appendix

\section{Fourth moments in a harmonic well}\label{app:moments}

Let $y=q(t)-q(0)$ be the displacement and $q_0=q(0)$ the initial position. For $U=Kq^2/2$, the joint moments $M_{abc}=\avg{y^a v^b q_0^c}$ with $a+b+c\le4$ obey
\begin{equation}
\frac{\dd M_{abc}}{\dd t} = a\,M_{a-1,b+1,c} - b\,\omega_K^2\big(M_{a+1,b-1,c}+M_{a,b-1,c+1}\big) + \mathcal{C}_{abc},
\end{equation}
where the first two terms describe free streaming and the harmonic force, and $\mathcal{C}_{abc}$ describes collisions. For the BGK model, each collision replaces $v^b$ by a fresh Maxwellian value, so $\mathcal{C}_{abc}=(m_b\,M_{a0c}-M_{abc})/\tau$, with $m_b=\avg{v^b}$ the $b$th moment of the Maxwellian; for the Langevin model, $\mathcal{C}_{abc}=[-b\,M_{abc}+b(b-1)\theta\,M_{a,b-2,c}]/\tau$. Initially $y=0$, and $v$ and $q_0$ are independent and drawn from the equilibrium distribution. The resulting 35 linear equations have constant coefficients and are solved by matrix exponentiation; the second moment reproduces Eq.~\eqref{eq:harm} to within $10^{-11}$, and the Langevin $\alpha_2$ vanishes to within $10^{-13}$.

\section{Numerical methods}\label{app:numerics}

\paragraph*{Matrix continued fractions.} We compute $D(\omega)=\int_0^\infty C_v(t)\,e^{i\omega t}\dd t=\avg{v\psi}_{\rm eq}$ from the backward equation $(i\omega+\mathcal L^\dagger)\psi=-v$, where
\begin{equation*}
\mathcal L^\dagger g=v\frac{\partial g}{\partial q}-\frac{1}{m}\frac{\partial U}{\partial q}\frac{\partial g}{\partial v}+\frac{\avg{g}_v-g}{\tau}
\end{equation*}
is the backward (adjoint) operator of the BGK equation and $\avg{g}_v=\int\phi_\theta g\,\dd v$ is the average over the Maxwellian velocity distribution. We expand $\psi(q,v)=\sum_n\sum_{|p|\le P}c_{n,p}\,e^{ik_pq}\,\mathrm{He}_n(v/\sqrt{\theta})/(n!)^{1/2}$, with $k_p=2\pi p/\ell'$, and collect the coefficients of Hermite mode $n$ in vectors $\mathbf c_n$ of length $2P+1$. The hierarchy then becomes the three-term recurrence
\begin{equation}
\mathbf Q_n^-\mathbf c_{n-1}+\mathbf Q_n\mathbf c_n+\mathbf Q_n^+\mathbf c_{n+1}=-\sqrt{\theta}\delta_{n1}\mathbf e_0,
\label{eq:mcf}
\end{equation}
with $\mathbf Q_n^-=\sqrt{\theta}\sqrt n\,\mathbf K$, $\mathbf Q_n=(i\omega-\gamma_n)\mathbf I$, and $\mathbf Q_n^+=\sqrt{\theta}\sqrt{n+1}\,(\mathbf K-\beta\mathbf U')$. Here $\mathbf K={\rm diag}(ik_p)$, $\mathbf U'$ is the convolution matrix of the Fourier coefficients of $\frac{\partial U}{\partial q}$, $\mathbf e_0$ is the unit vector for $p=0$, and $\gamma_n=(1-\delta_{n0})/\tau$ for strong collisions or $n/\tau$ for weak collisions. Setting $\mathbf c_{N+1}=0$, we eliminate the higher modes recursively, starting from $\mathbf S_N=-\mathbf Q_N^{-1}\mathbf Q_N^-$ and using $\mathbf S_n=-(\mathbf Q_n+\mathbf Q_n^+\mathbf S_{n+1})^{-1}\mathbf Q_n^-$, so that $\mathbf c_n=\mathbf S_n\mathbf c_{n-1}$ for $n\ge2$ and $\mathbf c_1=\mathbf S_1\mathbf c_0+\mathbf g_1$, with $\mathbf g_1=-(\mathbf Q_1+\mathbf Q_1^+\mathbf S_2)^{-1}\sqrt{\theta}\mathbf e_0$. The $n=0$ equation, $(\mathbf Q_0+\mathbf Q_0^+\mathbf S_1)\mathbf c_0=-\mathbf Q_0^+\mathbf g_1$, determines $\mathbf c_0$ up to an additive constant at $\omega=0$, which does not contribute to $D$. Finally, $D(\omega)=\sqrt{\theta}\sum_pc_{1,p}\hat\rho_{-p}$, where $\hat\rho_p$ are the Fourier coefficients of the normalized equilibrium density $e^{-\beta U}/\avg{e^{-\beta U}}$. Truncating at $N=2$ and taking $\omega\to0$ reproduces the closed form of Eq.~\eqref{eq:d2} (Appendix~\ref{app:derivations}).

Table~\ref{tab:conv} shows the convergence of $G=D'_\tau/\DLJ$ for $\beta\Delta U'=4$. For $\Wi'^2\le1$, the result does not depend on the tested Fourier cutoffs, and $N=40$ gives $G$ within 0.5\% of its converged value. For $\Wi'^2=10$ and 30, convergence requires both large $N$ and $P\ge48$: with $P=96$, doubling $N$ from 1280 to 2560 still changes $G$ by 0.2\% and 0.6\%, respectively, whereas with $P=24$ the values settle on an erroneous plateau. In Fig.~\ref{fig:rough}(a), we use $P=64$ and $N$ up to 1280, with extrapolation to large $N$ for $\Wi'^2\ge1$; at $\Wi'^2=10$, the extrapolated value, 0.538, lies 0.3\% above the value at $P=96$ and $N=2560$. For the MSD of Fig.~\ref{fig:rough}(b) ($\Wi'=1$), we use $P=24$ and $N=40$; increasing $N$ to 60 changes the MSD by 0.2\%.

\begin{table}[h]
\caption{Convergence of the hierarchy: $G=D'_\tau/\DLJ$ for fine wells of $4\,\kB T$ as a function of the Hermite order $N$, for Fourier cutoffs $P=24$, 48, and 96.}
\label{tab:conv}
\small
\begin{ruledtabular}
\begin{tabular}{ccccccccccc}
$\Wi'^2$ & $P$ & $N=10$ & 20 & 40 & 80 & 160 & 320 & 640 & 1280 & 2560 \\
\hline
0.1 & all & 0.9017 & 0.9018 & 0.9018 & 0.9018 & 0.9018 & 0.9018 & 0.9018 & 0.9018 & 0.9018 \\
1 & all & 0.6509 & 0.6666 & 0.6721 & 0.6741 & 0.6747 & 0.6750 & 0.6751 & 0.6751 & 0.6751 \\
10 & 24 & 0.3793 & 0.4520 & 0.4869 & 0.5101 & 0.5219 & 0.5291 & 0.5342 & 0.5391 & 0.5391 \\
 & 48 & 0.3793 & 0.4520 & 0.4869 & 0.5101 & 0.5219 & 0.5291 & 0.5329 & 0.5351 & 0.5369 \\
 & 96 & 0.3793 & 0.4520 & 0.4869 & 0.5101 & 0.5219 & 0.5291 & 0.5329 & 0.5351 & 0.5364 \\
30 & 24 & 0.2908 & 0.3698 & 0.4266 & 0.4605 & 0.4828 & 0.4968 & 0.5050 & 0.5207 & 0.5207 \\
 & 48 & 0.2908 & 0.3698 & 0.4266 & 0.4605 & 0.4828 & 0.4968 & 0.5055 & 0.5105 & 0.5158 \\
 & 96 & 0.2908 & 0.3698 & 0.4266 & 0.4605 & 0.4828 & 0.4968 & 0.5055 & 0.5105 & 0.5138 \\
\end{tabular}
\end{ruledtabular}
\end{table}

\paragraph*{Free-space equations of order $N$.} Applying Fourier and Laplace transforms to the truncated hierarchy~\eqref{eq:hier} with $\frac{\partial U}{\partial q}=0$ gives a linear algebraic system for $a_0,\dots,a_N$. Setting its determinant to zero, with $\frac{\partial}{\partial t}\to s$ and $\frac{\partial^2}{\partial q^2}\to-k^2$, gives the dispersion relations associated with Eqs.~\eqref{eq:N1}--\eqref{eq:N3}. Expanding their slowest root in powers of $D\tau k^2$ gives the decay rates quoted in Sec.~\ref{sec:free}. The exact BGK series follows from expanding in powers of $k$ the dispersion relation of the free particle, $1=\tau^{-1}\!\int\phi_\theta(v)\,[s+1/\tau+ikv]^{-1}\dd v$.

\paragraph*{Stability of the truncated hierarchy.} In terms of the rescaled moments $b_n=(n!)^{1/2}a_n$, the hierarchy~\eqref{eq:hier} with $\frac{\partial U}{\partial q}=0$ becomes
\begin{equation}
\frac{\partial b_n}{\partial t}+\sqrt{\theta}\,\frac{\partial}{\partial q}\big(\sqrt{n}\,b_{n-1}+\sqrt{n+1}\,b_{n+1}\big)=-\gamma_n b_n,
\end{equation}
with $\gamma_n=(1-\delta_{n0})/\tau$ for strong collisions and $\gamma_n=n/\tau$ for weak collisions. For a Fourier mode $e^{ikq}$, the system truncated at order $N$ reads $\dd\mathbf b/\dd t=-(ik\sqrt{\theta}\mathbf J+\boldsymbol\Gamma)\mathbf b$, where $\mathbf J$ is the real symmetric tridiagonal matrix with off-diagonal entries $\sqrt n$ and $\boldsymbol\Gamma={\rm diag}(\gamma_n)$. Because the transport term $ik\sqrt{\theta}\mathbf J$ only rotates $\mathbf b$ and the collision term only damps it,
\begin{equation}
\frac{\dd}{\dd t}\sum_{n=0}^N|b_n|^2=-2\sum_{n=0}^N\gamma_n|b_n|^2\le0
\end{equation}
for every wave number, every order $N$, and both collision types. All free-space truncations are therefore linearly stable, and $b_0=a_0$ is conserved at $k=0$, so total probability is conserved. Equations~\eqref{eq:N1}--\eqref{eq:N3} follow from this system by elimination and share its spectrum, so they are also stable. Stability does not guarantee positivity, however: at finite $N$, the density need not remain nonnegative at all times.

\paragraph*{MSD from $D(\omega)$.} We evaluate Eq.~\eqref{eq:msdspec} on 5000 logarithmically spaced frequencies from $10^{-7}$ to $10^{4.5}$ in units of $\sqrt{\theta}/\ell'$. For $t\ge\ell'/\sqrt{\theta}$, we subtract $D(0)$ from $\operatorname{Re}\,D(\omega)$ before integrating and add its contribution, $2D(0)t$, analytically. For free-space diffusion, this procedure reproduces Eq.~\eqref{eq:msd} to within $6\times10^{-5}$. For the second staircase of Fig.~S2, we use 1600 frequencies from $10^{-6}$ to $10^{4.3}$, which reproduce Eq.~\eqref{eq:msd} to within $3\times10^{-4}$.

\paragraph*{Kinetic Monte Carlo.} Between collisions, we integrate Newton's equations of motion with the velocity Verlet scheme, using time steps $\Delta t/\tau=0.005$ in the harmonic well and $\Delta t=\min(0.05\,\tau,\,0.05/\omega')$ on the rough landscapes ($\Delta t/\tau=0.036$--$0.04$ for the staircases and the runs of Sec.~\ref{subsec:a2caging}), so that $\omega'\Delta t=\min(0.05,\,0.05\,\Wi')\le0.05$ in every run. This time step resolves the oscillations inside the fine wells, including at large $\Wi'$, where the simulations replace the hierarchy in Fig.~\ref{fig:rough}(a). Integrating the open orbits of the long-flight limit with the same scheme changes $G_\infty$ from its exact value, 0.5077, by 0.11\% at $\omega'\Delta t=0.05$ and by 0.008\% at 0.0125. At $\Wi'^2=100$ and 1000, simulations with $\omega'\Delta t=0.05$ and 0.0125, driven by the same sequences of collision times and velocities, give values of $G$ that differ by $-0.006\pm0.012$ and $0.030\pm0.017$, consistent with zero within two standard errors; the open-orbit test indicates a discretization error of order 0.1\% in the long-flight limit.
At each time step, the velocity is redrawn from the Maxwellian distribution with probability $1-e^{-\Delta t/\tau}$. This procedure places the Poisson collision times on a grid of spacing $\Delta t$, with a survival probability that is exact at the grid points. The mean time between collisions increases by about $\Delta t/2$, but the free-particle diffusivity changes only by a relative amount $(\Delta t/\tau)^2/12$, at most $2\times10^{-4}$.
Free-space runs use exact event-driven flights ($4\times10^5$ trajectories); harmonic-well runs use $2\times10^5$ trajectories; the runs of Sec.~\ref{subsec:a2caging} use 8000 trajectories over $5\times10^5$ time steps; and the staircase runs use 4000 and 8000 trajectories over $2.5\times10^6$ and $3.1\times10^5$ time steps. For confined and periodic potentials, initial positions are sampled from the Boltzmann distribution (over one period for the unconfined periodic potential). Error bars are standard errors over 10--20 independent blocks of trajectories.

\paragraph*{Smoluchowski eigenvalue problem.} To test Zwanzig's effective diffusivity $D^*$ for case 4 (Sec.~\ref{sec:roughwell}), we compute the slowest relaxation rate of overdamped motion in the full potential of Eq.~\eqref{eq:pot}, that is, the smallest nonzero eigenvalue $\Lambda_1$ of the Smoluchowski operator,
\begin{equation*}
-D\frac{\dd}{\dd q}\Big(\frac{\dd\varphi}{\dd q}+\beta\frac{\dd U}{\dd q}\,\varphi\Big)=\Lambda\varphi ,
\end{equation*}
with zero-flux boundary conditions at $q=\pm8(\kB T/K)^{1/2}$, where the equilibrium density is negligible. We discretize $q$ on a uniform grid of spacing $h$, with transition rates $(D/h^2)\exp[-\beta(U_{i\pm1}-U_i)/2]$ between neighboring nodes. This second-order scheme satisfies detailed balance exactly, and rescaling by the square root of the Boltzmann weights makes the matrix symmetric and tridiagonal. We use $h=\ell'/100$, $\ell'/200$, and $\ell'/400$ and apply Richardson extrapolation; the extrapolated $\Lambda_1$ differs from its value at $h=\ell'/400$ by less than 0.02\%. Because overdamped motion with diffusivity $D_{\rm eff}$ relaxes in a harmonic well at the rate $D_{\rm eff}K/\kB T$, we define $D_{\rm eig}=\Lambda_1\kB T/K$.

\paragraph*{Published data.} The capillary-rise data of Ref.~\cite{zhao2023} (their Fig.~2) were extracted from the vector graphics of the published figure. The colloid data of Ref.~\cite{rusch2025} were digitized from the raster image of their Fig.~6; Supplementary Sec.~S7 describes how we located the experimental markers. The non-Gaussian parameters of Ref.~\cite{muralidharan2018sei} (their Fig.~5) were extracted from the vector graphics in the same way. Their MSDs (Fig.~3) and VACFs (Fig.~8) are raster images; we traced the curves by color and calibrated the axes using the labeled tick marks. The ballistic MSD, $3\kB Tt^2/m$, which involves no fitting, agrees with the traced curves within 11\% for $t\le10$~fs. Figure~3 of Ref.~\cite{ferrando1993strong} is a 300-dpi scan. Where its two curves are well separated, we fitted two parallel local lines to the dark pixels within $\pm0.07$ in their friction parameter $\gamma$; we did not use points near the crossing ($\gamma=1.5$--2).

\section{Relaxation-time correction and long-flight limit}\label{app:derivations}

\paragraph*{Cell problem at second Hermite order.} The long-time diffusivity follows from the mobility. A weak constant force $F$, added to $-\frac{\partial U}{\partial q}$, produces a mean velocity $\avg{\dot q}=\mu_FF$, where $\mu_F$ is the mobility, and $D'_\tau=\kB T\mu_F$. This Einstein relation holds for the present equilibrium process: the force enters Eq.~\eqref{eq:bgk} only through the streaming term, whereas collisions restore the Maxwellian $\phi_\theta$, so linear response theory gives the Green--Kubo integral of the velocity autocorrelation function. For the stationary hierarchy~\eqref{eq:hier} at $N=2$, with $\frac{\partial U}{\partial q}\to\frac{\partial U}{\partial q}-F$, the $n=0$ equation gives $\frac{\partial a_1}{\partial q}=0$, so the flux $j=\sqrt{\theta}a_1$ is uniform. The $n=2$ equation then gives $a_2=-\tau\sqrt{\theta}\beta\big(\frac{\partial U}{\partial q}-F\big)\,a_1$, and the $n=1$ equation becomes
\begin{equation}
\Big[\frac{\partial}{\partial q}+\beta\Big(\frac{\partial U}{\partial q}-F\Big)\Big]a_0=-\frac{a_1}{\tau\sqrt{\theta}}+2\tau\sqrt{\theta}\beta\,a_1\,\frac{\partial^2U}{\partial q^2} .
\end{equation}
To first order in $F$, $a_0$ equals $A\,e^{-\beta U}$ plus a periodic correction of order $F$, and $a_1$ is of order $F$. Multiplying by $e^{\beta U}$ and averaging over one period eliminates the correction, because $\avg{\frac{\partial(e^{\beta U}a_0)}{\partial q}}=0$ for any periodic $a_0$, and gives
\begin{equation}
\beta FA=\frac{a_1}{\tau\sqrt{\theta}}\Big[\avg{e^{\beta U}}+2D\tau\beta^2\Big\langle\Big(\frac{\partial U}{\partial q}\Big)^2e^{\beta U}\Big\rangle\Big],
\end{equation}
where we have used $\avg{e^{\beta U}\frac{\partial^2U}{\partial q^2}}=-\beta\avg{\big(\frac{\partial U}{\partial q}\big)^2e^{\beta U}}$, obtained by integration by parts, and $D=\theta\tau$. With the mean density $\bar\rho=A\avg{e^{-\beta U}}$, the mean velocity is $\avg{\dot q}=j/\bar\rho$, and $D'_\tau=\kB T\avg{\dot q}/F$ gives Eq.~\eqref{eq:d2}. Dropping $a_2$ (i.e., setting $N=1$) removes the second term in the brackets and recovers the Lifson--Jackson formula, Eq.~\eqref{eq:lj}, for any $\tau$.
For weak collisions, mode 2 relaxes at the rate $2/\tau$, which halves $a_2$ and hence the correction. Modes $n\ge3$ change $a_2$ only at relative order $(\lambda/\ell')^2\propto\Wi'^2$, where $\lambda$ is the ballistic distance defined after Eq.~\eqref{eq:wi}, so the term linear in $\Wi'^2$ is exact.
For the sinusoidal potential of Eq.~\eqref{eq:pot} with $z=\beta\Delta U'/2$, $\avg{e^{\beta U}}=I_0(z)$ and $\avg{\big(\frac{\partial U}{\partial q}\big)^2e^{\beta U}}=(\pi\Delta U'/\ell')^2\,I_1(z)/z$, so that $2D\tau\beta^2\avg{\big(\frac{\partial U}{\partial q}\big)^2e^{\beta U}}/\avg{e^{\beta U}}=2\Wi'^2I_1(z)/I_0(z)$.

\paragraph*{Long-flight limit.} When $\tau$ greatly exceeds the time needed to cross one period, the particle follows an orbit of fixed energy $E=mv^2/2+U(q)$ between collisions. Orbits with energies below the barrier, $E<U_{\max}$, are bounded and do not contribute to long-time transport. An open orbit advances at the mean velocity $\bar v(E)=\pm\ell'/T(E)$, where $T(E)=\int_0^{\ell'}\dd q/|v(q,E)|$ is the time to cross one period. A flight of duration $s$ then displaces the particle by $\bar v s$, up to a bounded remainder, and $s$ is exponentially distributed with mean $\tau$. Successive displacements $\bar vs$ are uncorrelated, because each collision redraws the velocity, and with it the direction of motion, independently of the past; the bounded remainders do not contribute at long times. The state immediately after a collision is distributed according to the equilibrium density in $(q,v)$. The long-flight diffusivity is therefore
\begin{equation}
D_\infty=\frac{\avg{(\bar vs)^2}}{2\avg{s}}=\tau\avg{\bar v^2}_{\rm eq},\qquad
\avg{\bar v^2}_{\rm eq}=\frac{2\ell'^2}{mZ}\int_{U_{\max}}^\infty\frac{e^{-\beta E}}{T(E)}\,\dd E,\qquad
Z=\ell'(2\pi\theta)^{1/2}\avg{e^{-\beta U}},
\end{equation}
where $2T(E)/m$ is the phase-space measure per unit energy of the open orbits at energy $E$. Dividing by $\DLJ=\theta\tau/(\avg{e^{\beta U}}\avg{e^{-\beta U}})$ gives Eq.~\eqref{eq:ginf}. Evaluating the integral for the sinusoidal potential gives the values of $G_\infty$ quoted in Sec.~\ref{sec:rough}; for $\beta\Delta U'=4$, it gives $G_\infty=0.508$.

\section{Lithium-ion model}\label{app:li}

\paragraph*{Separable cages.} For $U(\mathbf r)=\sum_i(\Delta U'/2)\cos(2\pi x_i/\ell')$, the force on $x_i$ depends only on $x_i$. Between collisions, the three coordinates move independently; at each collision, which occurs at rate $1/\tau$, all three velocity components are redrawn from independent Maxwellian distributions. Each coordinate, considered separately, therefore follows the one-dimensional BGK process, and $\avg{|\Delta\mathbf r|^2}=3\avg{\Delta x^2}$ exactly. Because collisions occur at the same times for all three coordinates, the coordinates are correlated in higher moments. With $\kappa_{4,x}=\avg{\Delta x^4}-3\avg{\Delta x^2}^2$ and $C_{xy}=\avg{\Delta x^2\Delta y^2}-\avg{\Delta x^2}^2$, the three-dimensional non-Gaussian parameter is exactly $\alpha_2=3\avg{|\Delta\mathbf r|^4}/(5\avg{|\Delta\mathbf r|^2}^2)-1=(\kappa_{4,x}+2C_{xy})/(5\avg{\Delta x^2}^2)$.

\paragraph*{Fits.} First, the harmonic MSD for three coordinates [Eq.~\eqref{eq:harm}, with $K$ replaced by $K_f$] is fitted to the simulated MSD for $t\le0.3$~ps, which gives $K_f$ and $\tau$ (RMS errors of 0.06--0.09 decades). Second, with $K_f$ and $\tau$ held fixed, $\ell'$ is chosen to minimize the mean-square error in $\log_{10}$ MSD at 45 logarithmically spaced times from 1~fs to the end of each simulated curve, and the barrier follows as $\Delta U'=K_f\ell'^2/(2\pi^2)$. The resulting values of $\Wi'^2$ are 0.19--0.25, and the long-time diffusion coefficients are $2.1\times10^{-10}$, $7.7\times10^{-9}$, and $8.7\times10^{-7}$~cm$^2$/s at 333, 500, and 700~K.

\paragraph*{Numerics.} The MSD is computed from $\operatorname{Re}\,D(\omega)$, obtained from the hierarchy with $N=40$ and $P=32$, on 1500 logarithmically spaced frequencies. Doubling $N$ changes the MSD by at most 1.3\%, and increasing $P$ to 48 changes it by less than $10^{-11}$. At long times, the frequency grid resolves the oscillations of the cosine in Eq.~\eqref{eq:msdspec} only below $\omega=10/t$; above this frequency, the cosine averages to zero, and we keep only the leading boundary term. For a free particle, this procedure reproduces Eq.~\eqref{eq:msd} within 0.4\%.

\paragraph*{Non-Gaussian parameter.} At 500 and 700~K, we compute $\alpha_2$ by KMC simulations of the three-dimensional model with the fitted parameters, without the independent-hop approximation: velocity Verlet steps of $\Delta t=0.1\,\tau$ ($\omega'\Delta t=0.044$--0.048), with all three velocity components redrawn at each collision, for 10\,000 trajectories up to 1~ns at 700~K and 6000 trajectories up to 4~ns at 500~K, starting from equilibrium. Error bars are standard errors over 20 blocks. The cross term $2C_{xy}/(5\avg{\Delta x^2}^2)$ contributes 3\% of $\alpha_2$ at its peak at 500~K and 0.1\% at 700~K.
At 333~K, the estimated hop rate per coordinate, about $6\times10^{-4}$~ns$^{-1}$, is too low for KMC over the simulated time window, and we use an estimate based on independent hops. At these barriers and values of $\Wi'$, nearly all hops are to a neighboring cage, so for hops of length $\ell'$ at the Poisson rate $2D'_\tau/\ell'^2$ per coordinate, the fourth cumulant of each coordinate grows as $\kappa_{4,x}=2D'_\tau\ell'^2t$. Neglecting $C_{xy}$ then gives $\alpha_2=\kappa_{4,x}/(5\avg{\Delta x^2}^2)$, with $\avg{\Delta x^2}=\avg{|\Delta\mathbf r|^2}/3$ taken from the hierarchy. This estimate holds once the motion inside the cage has relaxed, so Fig.~\ref{fig:ions}(b) shows it only from 1~ps onward. At 500 and 700~K, the estimate places the peak within 4\% of the height obtained by KMC and within 30\% of its time.

\paragraph*{Intercept.} We evaluate $T_c=-\operatorname{Im}\,D(\omega)/(\omega D'_\tau)$ at $\omega=10^{-4}D'_\tau/\ell'^2$, using the same hierarchy.

\paragraph*{Shared barrier.} For the shared-barrier test of Sec.~\ref{subsec:ions}, we keep $\tau=12$~fs and the cage stiffness $K_f$ determined from the fit to the first 0.3~ps, set $\Delta U'=0.49$~eV at all temperatures, take $\ell'=(2\pi^2\Delta U'/K_f)^{1/2}=2.73$, 2.89, and 3.30~\AA, and compute the MSD with the same numerical method.


\begin{thebibliography}{50}%
\makeatletter
\providecommand \@ifxundefined [1]{%
 \@ifx{#1\undefined}
}%
\providecommand \@ifnum [1]{%
 \ifnum #1\expandafter \@firstoftwo
 \else \expandafter \@secondoftwo
 \fi
}%
\providecommand \@ifx [1]{%
 \ifx #1\expandafter \@firstoftwo
 \else \expandafter \@secondoftwo
 \fi
}%
\providecommand \natexlab [1]{#1}%
\providecommand \enquote  [1]{``#1''}%
\providecommand \bibnamefont  [1]{#1}%
\providecommand \bibfnamefont [1]{#1}%
\providecommand \citenamefont [1]{#1}%
\providecommand \href@noop [0]{\@secondoftwo}%
\providecommand \href [0]{\begingroup \@sanitize@url \@href}%
\providecommand \@href[1]{\@@startlink{#1}\@@href}%
\providecommand \@@href[1]{\endgroup#1\@@endlink}%
\providecommand \@sanitize@url [0]{\catcode `\\12\catcode `\$12\catcode
  `\&12\catcode `\#12\catcode `\^12\catcode `\_12\catcode `\%12\relax}%
\providecommand \@@startlink[1]{}%
\providecommand \@@endlink[0]{}%
\providecommand \url  [0]{\begingroup\@sanitize@url \@url }%
\providecommand \@url [1]{\endgroup\@href {#1}{\urlprefix }}%
\providecommand \urlprefix  [0]{URL }%
\providecommand \Eprint [0]{\href }%
\providecommand \doibase [0]{https://doi.org/}%
\providecommand \selectlanguage [0]{\@gobble}%
\providecommand \bibinfo  [0]{\@secondoftwo}%
\providecommand \bibfield  [0]{\@secondoftwo}%
\providecommand \translation [1]{[#1]}%
\providecommand \BibitemOpen [0]{}%
\providecommand \bibitemStop [0]{}%
\providecommand \bibitemNoStop [0]{.\EOS\space}%
\providecommand \EOS [0]{\spacefactor3000\relax}%
\providecommand \BibitemShut  [1]{\csname bibitem#1\endcsname}%
\let\auto@bib@innerbib\@empty
\bibitem [{\citenamefont {Einstein}(1906)}]{einstein1906}%
  \BibitemOpen
  \bibfield  {author} {\bibinfo {author} {\bibfnamefont {A.}~\bibnamefont
  {Einstein}},\ }\bibfield  {title} {\bibinfo {title} {Zur {T}heorie der
  {B}rownschen {B}ewegung},\ }\href@noop {} {\bibfield  {journal} {\bibinfo
  {journal} {Ann. Phys. (Leipzig)}\ }\textbf {\bibinfo {volume} {19}},\
  \bibinfo {pages} {371} (\bibinfo {year} {1906})}\BibitemShut {NoStop}%
\bibitem [{\citenamefont {Li}\ \emph {et~al.}(2010)\citenamefont {Li},
  \citenamefont {Kheifets}, \citenamefont {Medellin},\ and\ \citenamefont
  {Raizen}}]{li2010}%
  \BibitemOpen
  \bibfield  {author} {\bibinfo {author} {\bibfnamefont {T.}~\bibnamefont
  {Li}}, \bibinfo {author} {\bibfnamefont {S.}~\bibnamefont {Kheifets}},
  \bibinfo {author} {\bibfnamefont {D.}~\bibnamefont {Medellin}},\ and\
  \bibinfo {author} {\bibfnamefont {M.~G.}\ \bibnamefont {Raizen}},\ }\bibfield
   {title} {\bibinfo {title} {Measurement of the instantaneous velocity of a
  {B}rownian particle},\ }\href {https://doi.org/10.1126/science.1189403}
  {\bibfield  {journal} {\bibinfo  {journal} {Science}\ }\textbf {\bibinfo
  {volume} {328}},\ \bibinfo {pages} {1673} (\bibinfo {year}
  {2010})}\BibitemShut {NoStop}%
\bibitem [{\citenamefont {Huang}\ \emph {et~al.}(2011)\citenamefont {Huang},
  \citenamefont {Chavez}, \citenamefont {Taute}, \citenamefont {Luki{\'c}},
  \citenamefont {Jeney}, \citenamefont {Raizen},\ and\ \citenamefont
  {Florin}}]{huang2011}%
  \BibitemOpen
  \bibfield  {author} {\bibinfo {author} {\bibfnamefont {R.}~\bibnamefont
  {Huang}}, \bibinfo {author} {\bibfnamefont {I.}~\bibnamefont {Chavez}},
  \bibinfo {author} {\bibfnamefont {K.~M.}\ \bibnamefont {Taute}}, \bibinfo
  {author} {\bibfnamefont {B.}~\bibnamefont {Luki{\'c}}}, \bibinfo {author}
  {\bibfnamefont {S.}~\bibnamefont {Jeney}}, \bibinfo {author} {\bibfnamefont
  {M.~G.}\ \bibnamefont {Raizen}},\ and\ \bibinfo {author} {\bibfnamefont
  {E.-L.}\ \bibnamefont {Florin}},\ }\bibfield  {title} {\bibinfo {title}
  {Direct observation of the full transition from ballistic to diffusive
  {B}rownian motion in a liquid},\ }\href {https://doi.org/10.1038/nphys1953}
  {\bibfield  {journal} {\bibinfo  {journal} {Nat. Phys.}\ }\textbf {\bibinfo
  {volume} {7}},\ \bibinfo {pages} {576} (\bibinfo {year} {2011})}\BibitemShut
  {NoStop}%
\bibitem [{\citenamefont {Uhlenbeck}\ and\ \citenamefont
  {Ornstein}(1930)}]{uhlenbeck1930}%
  \BibitemOpen
  \bibfield  {author} {\bibinfo {author} {\bibfnamefont {G.~E.}\ \bibnamefont
  {Uhlenbeck}}\ and\ \bibinfo {author} {\bibfnamefont {L.~S.}\ \bibnamefont
  {Ornstein}},\ }\bibfield  {title} {\bibinfo {title} {On the theory of the
  {B}rownian motion},\ }\href {https://doi.org/10.1103/PhysRev.36.823}
  {\bibfield  {journal} {\bibinfo  {journal} {Phys. Rev.}\ }\textbf {\bibinfo
  {volume} {36}},\ \bibinfo {pages} {823} (\bibinfo {year} {1930})}\BibitemShut
  {NoStop}%
\bibitem [{\citenamefont {Goldstein}(1951)}]{goldstein1951}%
  \BibitemOpen
  \bibfield  {author} {\bibinfo {author} {\bibfnamefont {S.}~\bibnamefont
  {Goldstein}},\ }\bibfield  {title} {\bibinfo {title} {On diffusion by
  discontinuous movements, and on the telegraph equation},\ }\href
  {https://doi.org/10.1093/qjmam/4.2.129} {\bibfield  {journal} {\bibinfo
  {journal} {Q. J. Mech. Appl. Math.}\ }\textbf {\bibinfo {volume} {4}},\
  \bibinfo {pages} {129} (\bibinfo {year} {1951})}\BibitemShut {NoStop}%
\bibitem [{\citenamefont {Kac}(1974)}]{kac1974}%
  \BibitemOpen
  \bibfield  {author} {\bibinfo {author} {\bibfnamefont {M.}~\bibnamefont
  {Kac}},\ }\bibfield  {title} {\bibinfo {title} {A stochastic model related to
  the telegrapher's equation},\ }\href@noop {} {\bibfield  {journal} {\bibinfo
  {journal} {Rocky Mountain J. Math.}\ }\textbf {\bibinfo {volume} {4}},\
  \bibinfo {pages} {497} (\bibinfo {year} {1974})}\BibitemShut {NoStop}%
\bibitem [{\citenamefont {Chandrasekhar}(1943)}]{chandrasekhar1943}%
  \BibitemOpen
  \bibfield  {author} {\bibinfo {author} {\bibfnamefont {S.}~\bibnamefont
  {Chandrasekhar}},\ }\bibfield  {title} {\bibinfo {title} {Stochastic problems
  in physics and astronomy},\ }\href {https://doi.org/10.1103/RevModPhys.15.1}
  {\bibfield  {journal} {\bibinfo  {journal} {Rev. Mod. Phys.}\ }\textbf
  {\bibinfo {volume} {15}},\ \bibinfo {pages} {1} (\bibinfo {year}
  {1943})}\BibitemShut {NoStop}%
\bibitem [{\citenamefont {Bosanquet}(1923)}]{bosanquet1923}%
  \BibitemOpen
  \bibfield  {author} {\bibinfo {author} {\bibfnamefont {C.~H.}\ \bibnamefont
  {Bosanquet}},\ }\bibfield  {title} {\bibinfo {title} {On the flow of liquids
  into capillary tubes},\ }\href@noop {} {\bibfield  {journal} {\bibinfo
  {journal} {Philos. Mag.}\ }\textbf {\bibinfo {volume} {45}},\ \bibinfo
  {pages} {525} (\bibinfo {year} {1923})}\BibitemShut {NoStop}%
\bibitem [{\citenamefont {Washburn}(1921)}]{washburn1921}%
  \BibitemOpen
  \bibfield  {author} {\bibinfo {author} {\bibfnamefont {E.~W.}\ \bibnamefont
  {Washburn}},\ }\bibfield  {title} {\bibinfo {title} {The dynamics of
  capillary flow},\ }\href {https://doi.org/10.1103/PhysRev.17.273} {\bibfield
  {journal} {\bibinfo  {journal} {Phys. Rev.}\ }\textbf {\bibinfo {volume}
  {17}},\ \bibinfo {pages} {273} (\bibinfo {year} {1921})}\BibitemShut
  {NoStop}%
\bibitem [{\citenamefont {Qu{\'e}r{\'e}}(1997)}]{quere1997}%
  \BibitemOpen
  \bibfield  {author} {\bibinfo {author} {\bibfnamefont {D.}~\bibnamefont
  {Qu{\'e}r{\'e}}},\ }\bibfield  {title} {\bibinfo {title} {Inertial
  capillarity},\ }\href {https://doi.org/10.1209/epl/i1997-00389-2} {\bibfield
  {journal} {\bibinfo  {journal} {Europhys. Lett.}\ }\textbf {\bibinfo {volume}
  {39}},\ \bibinfo {pages} {533} (\bibinfo {year} {1997})}\BibitemShut
  {NoStop}%
\bibitem [{\citenamefont {Lifson}\ and\ \citenamefont
  {Jackson}(1962)}]{lifson1962}%
  \BibitemOpen
  \bibfield  {author} {\bibinfo {author} {\bibfnamefont {S.}~\bibnamefont
  {Lifson}}\ and\ \bibinfo {author} {\bibfnamefont {J.~L.}\ \bibnamefont
  {Jackson}},\ }\bibfield  {title} {\bibinfo {title} {On the self-diffusion of
  ions in a polyelectrolyte solution},\ }\href
  {https://doi.org/10.1063/1.1732899} {\bibfield  {journal} {\bibinfo
  {journal} {J. Chem. Phys.}\ }\textbf {\bibinfo {volume} {36}},\ \bibinfo
  {pages} {2410} (\bibinfo {year} {1962})}\BibitemShut {NoStop}%
\bibitem [{\citenamefont {Zwanzig}(1988)}]{zwanzig1988}%
  \BibitemOpen
  \bibfield  {author} {\bibinfo {author} {\bibfnamefont {R.}~\bibnamefont
  {Zwanzig}},\ }\bibfield  {title} {\bibinfo {title} {Diffusion in a rough
  potential},\ }\href {https://doi.org/10.1073/pnas.85.7.2029} {\bibfield
  {journal} {\bibinfo  {journal} {Proc. Natl. Acad. Sci. U.S.A.}\ }\textbf
  {\bibinfo {volume} {85}},\ \bibinfo {pages} {2029} (\bibinfo {year}
  {1988})}\BibitemShut {NoStop}%
\bibitem [{\citenamefont {Colosqui}(2019)}]{colosqui2019}%
  \BibitemOpen
  \bibfield  {author} {\bibinfo {author} {\bibfnamefont {C.~E.}\ \bibnamefont
  {Colosqui}},\ }\bibfield  {title} {\bibinfo {title} {Diffusion in a rough
  potential: Dual-scale structure and regime crossovers},\ }\href
  {https://doi.org/10.1063/1.5096552} {\bibfield  {journal} {\bibinfo
  {journal} {J. Chem. Phys.}\ }\textbf {\bibinfo {volume} {150}},\ \bibinfo
  {pages} {181102} (\bibinfo {year} {2019})}\BibitemShut {NoStop}%
\bibitem [{\citenamefont {Bhatnagar}\ \emph {et~al.}(1954)\citenamefont
  {Bhatnagar}, \citenamefont {Gross},\ and\ \citenamefont {Krook}}]{bgk1954}%
  \BibitemOpen
  \bibfield  {author} {\bibinfo {author} {\bibfnamefont {P.~L.}\ \bibnamefont
  {Bhatnagar}}, \bibinfo {author} {\bibfnamefont {E.~P.}\ \bibnamefont
  {Gross}},\ and\ \bibinfo {author} {\bibfnamefont {M.}~\bibnamefont {Krook}},\
  }\bibfield  {title} {\bibinfo {title} {A model for collision processes in
  gases. {I}. {S}mall amplitude processes in charged and neutral one-component
  systems},\ }\href {https://doi.org/10.1103/PhysRev.94.511} {\bibfield
  {journal} {\bibinfo  {journal} {Phys. Rev.}\ }\textbf {\bibinfo {volume}
  {94}},\ \bibinfo {pages} {511} (\bibinfo {year} {1954})}\BibitemShut
  {NoStop}%
\bibitem [{\citenamefont {Yakhot}\ and\ \citenamefont
  {Colosqui}(2007)}]{yakhot2007stokes}%
  \BibitemOpen
  \bibfield  {author} {\bibinfo {author} {\bibfnamefont {V.}~\bibnamefont
  {Yakhot}}\ and\ \bibinfo {author} {\bibfnamefont {C.}~\bibnamefont
  {Colosqui}},\ }\bibfield  {title} {\bibinfo {title} {Stokes' second flow
  problem in a high-frequency limit: application to nanomechanical
  resonators},\ }\href {https://doi.org/10.1017/S0022112007007148} {\bibfield
  {journal} {\bibinfo  {journal} {J. Fluid Mech.}\ }\textbf {\bibinfo {volume}
  {586}},\ \bibinfo {pages} {249} (\bibinfo {year} {2007})}\BibitemShut
  {NoStop}%
\bibitem [{\citenamefont {Colosqui}\ \emph {et~al.}(2010)\citenamefont
  {Colosqui}, \citenamefont {Karabacak}, \citenamefont {Ekinci},\ and\
  \citenamefont {Yakhot}}]{colosqui2010lattice}%
  \BibitemOpen
  \bibfield  {author} {\bibinfo {author} {\bibfnamefont {C.~E.}\ \bibnamefont
  {Colosqui}}, \bibinfo {author} {\bibfnamefont {D.~M.}\ \bibnamefont
  {Karabacak}}, \bibinfo {author} {\bibfnamefont {K.~L.}\ \bibnamefont
  {Ekinci}},\ and\ \bibinfo {author} {\bibfnamefont {V.}~\bibnamefont
  {Yakhot}},\ }\bibfield  {title} {\bibinfo {title} {Lattice {B}oltzmann
  simulation of electromechanical resonators in gaseous media},\ }\href
  {https://doi.org/10.1017/S0022112010000042} {\bibfield  {journal} {\bibinfo
  {journal} {J. Fluid Mech.}\ }\textbf {\bibinfo {volume} {652}},\ \bibinfo
  {pages} {241} (\bibinfo {year} {2010})}\BibitemShut {NoStop}%
\bibitem [{\citenamefont {Colosqui}\ \emph {et~al.}(2009)\citenamefont
  {Colosqui}, \citenamefont {Chen}, \citenamefont {Shan}, \citenamefont
  {Staroselsky},\ and\ \citenamefont {Yakhot}}]{colosqui2009propagating}%
  \BibitemOpen
  \bibfield  {author} {\bibinfo {author} {\bibfnamefont {C.}~\bibnamefont
  {Colosqui}}, \bibinfo {author} {\bibfnamefont {H.}~\bibnamefont {Chen}},
  \bibinfo {author} {\bibfnamefont {X.}~\bibnamefont {Shan}}, \bibinfo {author}
  {\bibfnamefont {I.}~\bibnamefont {Staroselsky}},\ and\ \bibinfo {author}
  {\bibfnamefont {V.}~\bibnamefont {Yakhot}},\ }\bibfield  {title} {\bibinfo
  {title} {Propagating high-frequency shear waves in simple fluids},\ }\href
  {https://doi.org/10.1063/1.3059547} {\bibfield  {journal} {\bibinfo
  {journal} {Phys. Fluids}\ }\textbf {\bibinfo {volume} {21}},\ \bibinfo
  {pages} {013105} (\bibinfo {year} {2009})}\BibitemShut {NoStop}%
\bibitem [{\citenamefont {Karabacak}\ \emph {et~al.}(2007)\citenamefont
  {Karabacak}, \citenamefont {Yakhot},\ and\ \citenamefont
  {Ekinci}}]{karabacak2007high}%
  \BibitemOpen
  \bibfield  {author} {\bibinfo {author} {\bibfnamefont {D.~M.}\ \bibnamefont
  {Karabacak}}, \bibinfo {author} {\bibfnamefont {V.}~\bibnamefont {Yakhot}},\
  and\ \bibinfo {author} {\bibfnamefont {K.~L.}\ \bibnamefont {Ekinci}},\
  }\bibfield  {title} {\bibinfo {title} {High-frequency nanofluidics: An
  experimental study using nanomechanical resonators},\ }\href
  {https://doi.org/10.1103/PhysRevLett.98.254505} {\bibfield  {journal}
  {\bibinfo  {journal} {Phys. Rev. Lett.}\ }\textbf {\bibinfo {volume} {98}},\
  \bibinfo {pages} {254505} (\bibinfo {year} {2007})}\BibitemShut {NoStop}%
\bibitem [{\citenamefont {Shan}\ \emph {et~al.}(2006)\citenamefont {Shan},
  \citenamefont {Yuan},\ and\ \citenamefont {Chen}}]{shan2006}%
  \BibitemOpen
  \bibfield  {author} {\bibinfo {author} {\bibfnamefont {X.}~\bibnamefont
  {Shan}}, \bibinfo {author} {\bibfnamefont {X.-F.}\ \bibnamefont {Yuan}},\
  and\ \bibinfo {author} {\bibfnamefont {H.}~\bibnamefont {Chen}},\ }\bibfield
  {title} {\bibinfo {title} {Kinetic theory representation of hydrodynamics: a
  way beyond the {N}avier--{S}tokes equation},\ }\href
  {https://doi.org/10.1017/S0022112005008153} {\bibfield  {journal} {\bibinfo
  {journal} {J. Fluid Mech.}\ }\textbf {\bibinfo {volume} {550}},\ \bibinfo
  {pages} {413} (\bibinfo {year} {2006})}\BibitemShut {NoStop}%
\bibitem [{\citenamefont {Chen}\ \emph {et~al.}(2007)\citenamefont {Chen},
  \citenamefont {Orszag},\ and\ \citenamefont {Staroselsky}}]{chen2007}%
  \BibitemOpen
  \bibfield  {author} {\bibinfo {author} {\bibfnamefont {H.}~\bibnamefont
  {Chen}}, \bibinfo {author} {\bibfnamefont {S.~A.}\ \bibnamefont {Orszag}},\
  and\ \bibinfo {author} {\bibfnamefont {I.}~\bibnamefont {Staroselsky}},\
  }\bibfield  {title} {\bibinfo {title} {Macroscopic description of arbitrary
  {K}nudsen number flow using {B}oltzmann--{BGK} kinetic theory},\ }\href
  {https://doi.org/10.1017/S0022112006004241} {\bibfield  {journal} {\bibinfo
  {journal} {J. Fluid Mech.}\ }\textbf {\bibinfo {volume} {574}},\ \bibinfo
  {pages} {495} (\bibinfo {year} {2007})}\BibitemShut {NoStop}%
\bibitem [{\citenamefont {Colosqui}(2010)}]{colosqui2010}%
  \BibitemOpen
  \bibfield  {author} {\bibinfo {author} {\bibfnamefont {C.~E.}\ \bibnamefont
  {Colosqui}},\ }\bibfield  {title} {\bibinfo {title} {High-order hydrodynamics
  via lattice {Boltzmann} methods},\ }\href
  {https://doi.org/10.1103/PhysRevE.81.026702} {\bibfield  {journal} {\bibinfo
  {journal} {Phys. Rev. E}\ }\textbf {\bibinfo {volume} {81}},\ \bibinfo
  {pages} {026702} (\bibinfo {year} {2010})}\BibitemShut {NoStop}%
\bibitem [{\citenamefont {Nandyala}\ and\ \citenamefont
  {Colosqui}(2025)}]{nandyala2025dynamic}%
  \BibitemOpen
  \bibfield  {author} {\bibinfo {author} {\bibfnamefont {D.}~\bibnamefont
  {Nandyala}}\ and\ \bibinfo {author} {\bibfnamefont {C.~E.}\ \bibnamefont
  {Colosqui}},\ }\bibfield  {title} {\bibinfo {title} {Dynamic-kinetic
  crossovers in colloidal and multiphase systems induced by nanoscale
  interfacial features},\ }\href {https://doi.org/10.1039/D5SM01002K}
  {\bibfield  {journal} {\bibinfo  {journal} {Soft Matter}\ }\textbf {\bibinfo
  {volume} {21}},\ \bibinfo {pages} {8961} (\bibinfo {year}
  {2025})}\BibitemShut {NoStop}%
\bibitem [{\citenamefont {Colosqui}\ \emph {et~al.}(2013)\citenamefont
  {Colosqui}, \citenamefont {Morris},\ and\ \citenamefont
  {Koplik}}]{colosqui2013}%
  \BibitemOpen
  \bibfield  {author} {\bibinfo {author} {\bibfnamefont {C.~E.}\ \bibnamefont
  {Colosqui}}, \bibinfo {author} {\bibfnamefont {J.~F.}\ \bibnamefont
  {Morris}},\ and\ \bibinfo {author} {\bibfnamefont {J.}~\bibnamefont
  {Koplik}},\ }\bibfield  {title} {\bibinfo {title} {Colloidal adsorption at
  fluid interfaces: Regime crossover from fast relaxation to physical aging},\
  }\href {https://doi.org/10.1103/PhysRevLett.111.028302} {\bibfield  {journal}
  {\bibinfo  {journal} {Phys. Rev. Lett.}\ }\textbf {\bibinfo {volume} {111}},\
  \bibinfo {pages} {028302} (\bibinfo {year} {2013})}\BibitemShut {NoStop}%
\bibitem [{\citenamefont {Rahmani}\ \emph {et~al.}(2016)\citenamefont
  {Rahmani}, \citenamefont {Wang}, \citenamefont {Manoharan},\ and\
  \citenamefont {Colosqui}}]{rahmani2016colloidal}%
  \BibitemOpen
  \bibfield  {author} {\bibinfo {author} {\bibfnamefont {A.~M.}\ \bibnamefont
  {Rahmani}}, \bibinfo {author} {\bibfnamefont {A.}~\bibnamefont {Wang}},
  \bibinfo {author} {\bibfnamefont {V.~N.}\ \bibnamefont {Manoharan}},\ and\
  \bibinfo {author} {\bibfnamefont {C.~E.}\ \bibnamefont {Colosqui}},\
  }\bibfield  {title} {\bibinfo {title} {Colloidal particle adsorption at
  liquid interfaces: capillary driven dynamics and thermally activated
  kinetics},\ }\href {https://doi.org/10.1039/C6SM00966B} {\bibfield  {journal}
  {\bibinfo  {journal} {Soft Matter}\ }\textbf {\bibinfo {volume} {12}},\
  \bibinfo {pages} {6365} (\bibinfo {year} {2016})}\BibitemShut {NoStop}%
\bibitem [{\citenamefont {Razavi}\ \emph {et~al.}(2014)\citenamefont {Razavi},
  \citenamefont {Kretzschmar}, \citenamefont {Koplik},\ and\ \citenamefont
  {Colosqui}}]{razavi2014nanoparticles}%
  \BibitemOpen
  \bibfield  {author} {\bibinfo {author} {\bibfnamefont {S.}~\bibnamefont
  {Razavi}}, \bibinfo {author} {\bibfnamefont {I.}~\bibnamefont {Kretzschmar}},
  \bibinfo {author} {\bibfnamefont {J.}~\bibnamefont {Koplik}},\ and\ \bibinfo
  {author} {\bibfnamefont {C.~E.}\ \bibnamefont {Colosqui}},\ }\bibfield
  {title} {\bibinfo {title} {Nanoparticles at liquid interfaces: Rotational
  dynamics and angular locking},\ }\href {https://doi.org/10.1063/1.4849135}
  {\bibfield  {journal} {\bibinfo  {journal} {J. Chem. Phys.}\ }\textbf
  {\bibinfo {volume} {140}},\ \bibinfo {pages} {014904} (\bibinfo {year}
  {2014})}\BibitemShut {NoStop}%
\bibitem [{\citenamefont {Yin}\ \emph {et~al.}(2018)\citenamefont {Yin},
  \citenamefont {Shin}, \citenamefont {Frechette}, \citenamefont {Colosqui},\
  and\ \citenamefont {Drazer}}]{yin2018dynamic}%
  \BibitemOpen
  \bibfield  {author} {\bibinfo {author} {\bibfnamefont {T.}~\bibnamefont
  {Yin}}, \bibinfo {author} {\bibfnamefont {D.}~\bibnamefont {Shin}}, \bibinfo
  {author} {\bibfnamefont {J.}~\bibnamefont {Frechette}}, \bibinfo {author}
  {\bibfnamefont {C.~E.}\ \bibnamefont {Colosqui}},\ and\ \bibinfo {author}
  {\bibfnamefont {G.}~\bibnamefont {Drazer}},\ }\bibfield  {title} {\bibinfo
  {title} {Dynamic effects on the mobilization of a deposited nanoparticle by a
  moving liquid-liquid interface},\ }\href@noop {} {\bibfield  {journal}
  {\bibinfo  {journal} {Phys. Rev. Lett.}\ }\textbf {\bibinfo {volume} {121}},\
  \bibinfo {pages} {238002} (\bibinfo {year} {2018})}\BibitemShut {NoStop}%
\bibitem [{\citenamefont {Singletary}\ \emph
  {et~al.}(2024{\natexlab{a}})\citenamefont {Singletary}, \citenamefont
  {Drazer}, \citenamefont {Marschilok}, \citenamefont {Takeuchi}, \citenamefont
  {Takeuchi},\ and\ \citenamefont {Colosqui}}]{singletary2024kinetic}%
  \BibitemOpen
  \bibfield  {author} {\bibinfo {author} {\bibfnamefont {T.}~\bibnamefont
  {Singletary}}, \bibinfo {author} {\bibfnamefont {G.}~\bibnamefont {Drazer}},
  \bibinfo {author} {\bibfnamefont {A.~C.}\ \bibnamefont {Marschilok}},
  \bibinfo {author} {\bibfnamefont {E.~S.}\ \bibnamefont {Takeuchi}}, \bibinfo
  {author} {\bibfnamefont {K.~J.}\ \bibnamefont {Takeuchi}},\ and\ \bibinfo
  {author} {\bibfnamefont {C.~E.}\ \bibnamefont {Colosqui}},\ }\bibfield
  {title} {\bibinfo {title} {Kinetic trapping of nanoparticles by
  solvent-induced interactions},\ }\href {https://doi.org/10.1039/D3NR06469G}
  {\bibfield  {journal} {\bibinfo  {journal} {Nanoscale}\ }\textbf {\bibinfo
  {volume} {16}},\ \bibinfo {pages} {5374} (\bibinfo {year}
  {2024}{\natexlab{a}})}\BibitemShut {NoStop}%
\bibitem [{\citenamefont {Singletary}\ \emph
  {et~al.}(2024{\natexlab{b}})\citenamefont {Singletary}, \citenamefont
  {Iranmanesh},\ and\ \citenamefont {Colosqui}}]{singletary2024surface}%
  \BibitemOpen
  \bibfield  {author} {\bibinfo {author} {\bibfnamefont {T.}~\bibnamefont
  {Singletary}}, \bibinfo {author} {\bibfnamefont {N.}~\bibnamefont
  {Iranmanesh}},\ and\ \bibinfo {author} {\bibfnamefont {C.~E.}\ \bibnamefont
  {Colosqui}},\ }\bibfield  {title} {\bibinfo {title} {The surface diffusivity
  of nanoparticles physically adsorbed at a solid--liquid interface},\ }\href
  {https://doi.org/10.1039/D4SM00992D} {\bibfield  {journal} {\bibinfo
  {journal} {Soft Matter}\ }\textbf {\bibinfo {volume} {20}},\ \bibinfo {pages}
  {8446} (\bibinfo {year} {2024}{\natexlab{b}})}\BibitemShut {NoStop}%
\bibitem [{\citenamefont {Colosqui}\ \emph {et~al.}(2015)\citenamefont
  {Colosqui}, \citenamefont {Teng},\ and\ \citenamefont
  {Rahmani}}]{colosqui2015}%
  \BibitemOpen
  \bibfield  {author} {\bibinfo {author} {\bibfnamefont {C.~E.}\ \bibnamefont
  {Colosqui}}, \bibinfo {author} {\bibfnamefont {T.}~\bibnamefont {Teng}},\
  and\ \bibinfo {author} {\bibfnamefont {A.~M.}\ \bibnamefont {Rahmani}},\
  }\bibfield  {title} {\bibinfo {title} {Wetting driven by thermal fluctuations
  on terraced nanostructures},\ }\href
  {https://doi.org/10.1103/PhysRevLett.115.154504} {\bibfield  {journal}
  {\bibinfo  {journal} {Phys. Rev. Lett.}\ }\textbf {\bibinfo {volume} {115}},\
  \bibinfo {pages} {154504} (\bibinfo {year} {2015})}\BibitemShut {NoStop}%
\bibitem [{\citenamefont {Jose}\ \emph {et~al.}(2018)\citenamefont {Jose},
  \citenamefont {Nandyala}, \citenamefont {Cubaud},\ and\ \citenamefont
  {Colosqui}}]{jose2018physical}%
  \BibitemOpen
  \bibfield  {author} {\bibinfo {author} {\bibfnamefont {B.~M.}\ \bibnamefont
  {Jose}}, \bibinfo {author} {\bibfnamefont {D.}~\bibnamefont {Nandyala}},
  \bibinfo {author} {\bibfnamefont {T.}~\bibnamefont {Cubaud}},\ and\ \bibinfo
  {author} {\bibfnamefont {C.~E.}\ \bibnamefont {Colosqui}},\ }\bibfield
  {title} {\bibinfo {title} {Physical ageing of spreading droplets in a viscous
  ambient phase},\ }\href {https://doi.org/10.1038/s41598-018-32392-4}
  {\bibfield  {journal} {\bibinfo  {journal} {Sci. Rep.}\ }\textbf {\bibinfo
  {volume} {8}},\ \bibinfo {pages} {14159} (\bibinfo {year}
  {2018})}\BibitemShut {NoStop}%
\bibitem [{\citenamefont {Colosqui}\ \emph {et~al.}(2016)\citenamefont
  {Colosqui}, \citenamefont {Wexler}, \citenamefont {Liu},\ and\ \citenamefont
  {Stone}}]{colosqui2016}%
  \BibitemOpen
  \bibfield  {author} {\bibinfo {author} {\bibfnamefont {C.~E.}\ \bibnamefont
  {Colosqui}}, \bibinfo {author} {\bibfnamefont {J.~S.}\ \bibnamefont
  {Wexler}}, \bibinfo {author} {\bibfnamefont {Y.}~\bibnamefont {Liu}},\ and\
  \bibinfo {author} {\bibfnamefont {H.~A.}\ \bibnamefont {Stone}},\ }\bibfield
  {title} {\bibinfo {title} {Crossover from shear-driven to thermally activated
  drainage of liquid-infused microscale capillaries},\ }\href
  {https://doi.org/10.1103/PhysRevFluids.1.064101} {\bibfield  {journal}
  {\bibinfo  {journal} {Phys. Rev. Fluids}\ }\textbf {\bibinfo {volume} {1}},\
  \bibinfo {pages} {064101} (\bibinfo {year} {2016})}\BibitemShut {NoStop}%
\bibitem [{\citenamefont {Zhao}\ \emph {et~al.}(2023)\citenamefont {Zhao},
  \citenamefont {Al~Hossain}, \citenamefont {Colosqui},\ and\ \citenamefont
  {Roch{\'e}}}]{zhao2023}%
  \BibitemOpen
  \bibfield  {author} {\bibinfo {author} {\bibfnamefont {M.}~\bibnamefont
  {Zhao}}, \bibinfo {author} {\bibfnamefont {A.}~\bibnamefont {Al~Hossain}},
  \bibinfo {author} {\bibfnamefont {C.~E.}\ \bibnamefont {Colosqui}},\ and\
  \bibinfo {author} {\bibfnamefont {M.}~\bibnamefont {Roch{\'e}}},\ }\bibfield
  {title} {\bibinfo {title} {Anomalous near-equilibrium capillary imbibition
  induced by nanoscale surface topography},\ }\href
  {https://doi.org/10.1016/j.colsurfa.2023.132261} {\bibfield  {journal}
  {\bibinfo  {journal} {Colloids Surf. A}\ }\textbf {\bibinfo {volume} {676}},\
  \bibinfo {pages} {132261} (\bibinfo {year} {2023})}\BibitemShut {NoStop}%
\bibitem [{\citenamefont {Ferrando}\ \emph {et~al.}(1993)\citenamefont
  {Ferrando}, \citenamefont {Spadacini},\ and\ \citenamefont
  {Tommei}}]{ferrando1993strong}%
  \BibitemOpen
  \bibfield  {author} {\bibinfo {author} {\bibfnamefont {R.}~\bibnamefont
  {Ferrando}}, \bibinfo {author} {\bibfnamefont {R.}~\bibnamefont
  {Spadacini}},\ and\ \bibinfo {author} {\bibfnamefont {G.~E.}\ \bibnamefont
  {Tommei}},\ }\bibfield  {title} {\bibinfo {title} {Diffusion in a periodic
  potential in the strong collision limit},\ }\href
  {https://doi.org/10.1016/0009-2614(93)85274-R} {\bibfield  {journal}
  {\bibinfo  {journal} {Chem. Phys. Lett.}\ }\textbf {\bibinfo {volume}
  {202}},\ \bibinfo {pages} {248} (\bibinfo {year} {1993})}\BibitemShut
  {NoStop}%
\bibitem [{\citenamefont {Ferrando}\ \emph {et~al.}(2000)\citenamefont
  {Ferrando}, \citenamefont {Montalenti}, \citenamefont {Spadacini},\ and\
  \citenamefont {Tommei}}]{ferrando2000long}%
  \BibitemOpen
  \bibfield  {author} {\bibinfo {author} {\bibfnamefont {R.}~\bibnamefont
  {Ferrando}}, \bibinfo {author} {\bibfnamefont {F.}~\bibnamefont
  {Montalenti}}, \bibinfo {author} {\bibfnamefont {R.}~\bibnamefont
  {Spadacini}},\ and\ \bibinfo {author} {\bibfnamefont {G.~E.}\ \bibnamefont
  {Tommei}},\ }\bibfield  {title} {\bibinfo {title} {Long jumps in the
  strong-collision model},\ }\href {https://doi.org/10.1103/PhysRevE.61.6344}
  {\bibfield  {journal} {\bibinfo  {journal} {Phys. Rev. E}\ }\textbf {\bibinfo
  {volume} {61}},\ \bibinfo {pages} {6344} (\bibinfo {year}
  {2000})}\BibitemShut {NoStop}%
\bibitem [{\citenamefont {Dechant}\ \emph {et~al.}(2019)\citenamefont
  {Dechant}, \citenamefont {Kindermann}, \citenamefont {Widera},\ and\
  \citenamefont {Lutz}}]{dechant2019ctrw}%
  \BibitemOpen
  \bibfield  {author} {\bibinfo {author} {\bibfnamefont {A.}~\bibnamefont
  {Dechant}}, \bibinfo {author} {\bibfnamefont {F.}~\bibnamefont {Kindermann}},
  \bibinfo {author} {\bibfnamefont {A.}~\bibnamefont {Widera}},\ and\ \bibinfo
  {author} {\bibfnamefont {E.}~\bibnamefont {Lutz}},\ }\bibfield  {title}
  {\bibinfo {title} {Continuous-time random walk for a particle in a periodic
  potential},\ }\href {https://doi.org/10.1103/PhysRevLett.123.070602}
  {\bibfield  {journal} {\bibinfo  {journal} {Phys. Rev. Lett.}\ }\textbf
  {\bibinfo {volume} {123}},\ \bibinfo {pages} {070602} (\bibinfo {year}
  {2019})}\BibitemShut {NoStop}%
\bibitem [{\citenamefont {Andersen}(1980)}]{andersen1980}%
  \BibitemOpen
  \bibfield  {author} {\bibinfo {author} {\bibfnamefont {H.~C.}\ \bibnamefont
  {Andersen}},\ }\bibfield  {title} {\bibinfo {title} {Molecular dynamics
  simulations at constant pressure and/or temperature},\ }\href@noop {}
  {\bibfield  {journal} {\bibinfo  {journal} {J. Chem. Phys.}\ }\textbf
  {\bibinfo {volume} {72}},\ \bibinfo {pages} {2384} (\bibinfo {year}
  {1980})}\BibitemShut {NoStop}%
\bibitem [{\citenamefont {Rahman}(1964)}]{rahman1964}%
  \BibitemOpen
  \bibfield  {author} {\bibinfo {author} {\bibfnamefont {A.}~\bibnamefont
  {Rahman}},\ }\bibfield  {title} {\bibinfo {title} {Correlations in the motion
  of atoms in liquid argon},\ }\href {https://doi.org/10.1103/PhysRev.136.A405}
  {\bibfield  {journal} {\bibinfo  {journal} {Phys. Rev.}\ }\textbf {\bibinfo
  {volume} {136}},\ \bibinfo {pages} {A405} (\bibinfo {year}
  {1964})}\BibitemShut {NoStop}%
\bibitem [{\citenamefont {Wang}\ \emph {et~al.}(2009)\citenamefont {Wang},
  \citenamefont {Anthony}, \citenamefont {Bae},\ and\ \citenamefont
  {Granick}}]{wang2009}%
  \BibitemOpen
  \bibfield  {author} {\bibinfo {author} {\bibfnamefont {B.}~\bibnamefont
  {Wang}}, \bibinfo {author} {\bibfnamefont {S.~M.}\ \bibnamefont {Anthony}},
  \bibinfo {author} {\bibfnamefont {S.~C.}\ \bibnamefont {Bae}},\ and\ \bibinfo
  {author} {\bibfnamefont {S.}~\bibnamefont {Granick}},\ }\bibfield  {title}
  {\bibinfo {title} {Anomalous yet {B}rownian},\ }\href
  {https://doi.org/10.1073/pnas.0903554106} {\bibfield  {journal} {\bibinfo
  {journal} {Proc. Natl. Acad. Sci. U.S.A.}\ }\textbf {\bibinfo {volume}
  {106}},\ \bibinfo {pages} {15160} (\bibinfo {year} {2009})}\BibitemShut
  {NoStop}%
\bibitem [{\citenamefont {Chubynsky}\ and\ \citenamefont
  {Slater}(2014)}]{chubynsky2014}%
  \BibitemOpen
  \bibfield  {author} {\bibinfo {author} {\bibfnamefont {M.~V.}\ \bibnamefont
  {Chubynsky}}\ and\ \bibinfo {author} {\bibfnamefont {G.~W.}\ \bibnamefont
  {Slater}},\ }\bibfield  {title} {\bibinfo {title} {Diffusing diffusivity: A
  model for anomalous, yet {B}rownian, diffusion},\ }\href@noop {} {\bibfield
  {journal} {\bibinfo  {journal} {Phys. Rev. Lett.}\ }\textbf {\bibinfo
  {volume} {113}},\ \bibinfo {pages} {098302} (\bibinfo {year}
  {2014})}\BibitemShut {NoStop}%
\bibitem [{\citenamefont {Yamaguchi}\ and\ \citenamefont
  {Kimura}(2001)}]{yamaguchi2001}%
  \BibitemOpen
  \bibfield  {author} {\bibinfo {author} {\bibfnamefont {T.}~\bibnamefont
  {Yamaguchi}}\ and\ \bibinfo {author} {\bibfnamefont {Y.}~\bibnamefont
  {Kimura}},\ }\bibfield  {title} {\bibinfo {title} {Non-{G}aussian dynamics of
  a dilute hard-sphere gas},\ }\href@noop {} {\bibfield  {journal} {\bibinfo
  {journal} {J. Chem. Phys.}\ }\textbf {\bibinfo {volume} {114}},\ \bibinfo
  {pages} {3029} (\bibinfo {year} {2001})}\BibitemShut {NoStop}%
\bibitem [{\citenamefont {Franosch}\ \emph {et~al.}(2011)\citenamefont
  {Franosch}, \citenamefont {Grimm}, \citenamefont {Belushkin}, \citenamefont
  {Mor}, \citenamefont {Foffi}, \citenamefont {Forr{\'o}},\ and\ \citenamefont
  {Jeney}}]{franosch2011}%
  \BibitemOpen
  \bibfield  {author} {\bibinfo {author} {\bibfnamefont {T.}~\bibnamefont
  {Franosch}}, \bibinfo {author} {\bibfnamefont {M.}~\bibnamefont {Grimm}},
  \bibinfo {author} {\bibfnamefont {M.}~\bibnamefont {Belushkin}}, \bibinfo
  {author} {\bibfnamefont {F.~M.}\ \bibnamefont {Mor}}, \bibinfo {author}
  {\bibfnamefont {G.}~\bibnamefont {Foffi}}, \bibinfo {author} {\bibfnamefont
  {L.}~\bibnamefont {Forr{\'o}}},\ and\ \bibinfo {author} {\bibfnamefont
  {S.}~\bibnamefont {Jeney}},\ }\bibfield  {title} {\bibinfo {title}
  {Resonances arising from hydrodynamic memory in {Brownian} motion},\ }\href
  {https://doi.org/10.1038/nature10498} {\bibfield  {journal} {\bibinfo
  {journal} {Nature}\ }\textbf {\bibinfo {volume} {478}},\ \bibinfo {pages}
  {85} (\bibinfo {year} {2011})}\BibitemShut {NoStop}%
\bibitem [{\citenamefont {Hairer}\ and\ \citenamefont
  {Pavliotis}(2008)}]{hairer2008ballistic}%
  \BibitemOpen
  \bibfield  {author} {\bibinfo {author} {\bibfnamefont {M.}~\bibnamefont
  {Hairer}}\ and\ \bibinfo {author} {\bibfnamefont {G.~A.}\ \bibnamefont
  {Pavliotis}},\ }\bibfield  {title} {\bibinfo {title} {From ballistic to
  diffusive behavior in periodic potentials},\ }\href
  {https://doi.org/10.1007/s10955-008-9493-3} {\bibfield  {journal} {\bibinfo
  {journal} {J. Stat. Phys.}\ }\textbf {\bibinfo {volume} {131}},\ \bibinfo
  {pages} {175} (\bibinfo {year} {2008})}\BibitemShut {NoStop}%
\bibitem [{sup()}]{supp}%
  \BibitemOpen
  \href@noop {} {}\bibinfo {note} {See Supplementary Material for Fig.~S1,
  Table~S1, the simulation details, and the long-time limits of
  $\alpha_2\langle\Delta q^2\rangle$.}\BibitemShut {Stop}%
\bibitem [{\citenamefont {Dean}\ and\ \citenamefont
  {Oshanin}(2014)}]{dean2014approach}%
  \BibitemOpen
  \bibfield  {author} {\bibinfo {author} {\bibfnamefont {D.~S.}\ \bibnamefont
  {Dean}}\ and\ \bibinfo {author} {\bibfnamefont {G.}~\bibnamefont {Oshanin}},\
  }\bibfield  {title} {\bibinfo {title} {Approach to asymptotically diffusive
  behavior for {B}rownian particles in periodic potentials: Extracting
  information from transients},\ }\href
  {https://doi.org/10.1103/PhysRevE.90.022112} {\bibfield  {journal} {\bibinfo
  {journal} {Phys. Rev. E}\ }\textbf {\bibinfo {volume} {90}},\ \bibinfo
  {pages} {022112} (\bibinfo {year} {2014})}\BibitemShut {NoStop}%
\bibitem [{\citenamefont {Smith}(2001)}]{smith2001}%
  \BibitemOpen
  \bibfield  {author} {\bibinfo {author} {\bibfnamefont {N.~V.}\ \bibnamefont
  {Smith}},\ }\bibfield  {title} {\bibinfo {title} {Classical generalization of
  the {D}rude formula for the optical conductivity},\ }\href
  {https://doi.org/10.1103/PhysRevB.64.155106} {\bibfield  {journal} {\bibinfo
  {journal} {Phys. Rev. B}\ }\textbf {\bibinfo {volume} {64}},\ \bibinfo
  {pages} {155106} (\bibinfo {year} {2001})}\BibitemShut {NoStop}%
\bibitem [{\citenamefont {Cocker}\ \emph {et~al.}(2017)\citenamefont {Cocker},
  \citenamefont {Baillie}, \citenamefont {Buruma}, \citenamefont {Titova},
  \citenamefont {Sydora}, \citenamefont {Marsiglio},\ and\ \citenamefont
  {Hegmann}}]{cocker2017}%
  \BibitemOpen
  \bibfield  {author} {\bibinfo {author} {\bibfnamefont {T.~L.}\ \bibnamefont
  {Cocker}}, \bibinfo {author} {\bibfnamefont {D.}~\bibnamefont {Baillie}},
  \bibinfo {author} {\bibfnamefont {M.}~\bibnamefont {Buruma}}, \bibinfo
  {author} {\bibfnamefont {L.~V.}\ \bibnamefont {Titova}}, \bibinfo {author}
  {\bibfnamefont {R.~D.}\ \bibnamefont {Sydora}}, \bibinfo {author}
  {\bibfnamefont {F.}~\bibnamefont {Marsiglio}},\ and\ \bibinfo {author}
  {\bibfnamefont {F.~A.}\ \bibnamefont {Hegmann}},\ }\bibfield  {title}
  {\bibinfo {title} {Microscopic origin of the {D}rude-{S}mith model},\ }\href
  {https://doi.org/10.1103/PhysRevB.96.205439} {\bibfield  {journal} {\bibinfo
  {journal} {Phys. Rev. B}\ }\textbf {\bibinfo {volume} {96}},\ \bibinfo
  {pages} {205439} (\bibinfo {year} {2017})}\BibitemShut {NoStop}%
\bibitem [{\citenamefont {Li}\ and\ \citenamefont
  {Raizen}(2013)}]{li2013review}%
  \BibitemOpen
  \bibfield  {author} {\bibinfo {author} {\bibfnamefont {T.}~\bibnamefont
  {Li}}\ and\ \bibinfo {author} {\bibfnamefont {M.~G.}\ \bibnamefont
  {Raizen}},\ }\bibfield  {title} {\bibinfo {title} {Brownian motion at short
  time scales},\ }\href {https://doi.org/10.1002/andp.201200232} {\bibfield
  {journal} {\bibinfo  {journal} {Ann. Phys. (Berlin)}\ }\textbf {\bibinfo
  {volume} {525}},\ \bibinfo {pages} {281} (\bibinfo {year}
  {2013})}\BibitemShut {NoStop}%
\bibitem [{\citenamefont {Qu{\'e}r{\'e}}\ \emph {et~al.}(1999)\citenamefont
  {Qu{\'e}r{\'e}}, \citenamefont {Rapha{\"e}l},\ and\ \citenamefont
  {Ollitrault}}]{quere1999}%
  \BibitemOpen
  \bibfield  {author} {\bibinfo {author} {\bibfnamefont {D.}~\bibnamefont
  {Qu{\'e}r{\'e}}}, \bibinfo {author} {\bibfnamefont {{\'E}.}~\bibnamefont
  {Rapha{\"e}l}},\ and\ \bibinfo {author} {\bibfnamefont {J.-Y.}\ \bibnamefont
  {Ollitrault}},\ }\bibfield  {title} {\bibinfo {title} {Rebounds in a
  capillary tube},\ }\href {https://doi.org/10.1021/la9801615} {\bibfield
  {journal} {\bibinfo  {journal} {Langmuir}\ }\textbf {\bibinfo {volume}
  {15}},\ \bibinfo {pages} {3679} (\bibinfo {year} {1999})}\BibitemShut
  {NoStop}%
\bibitem [{\citenamefont {Muralidharan}\ \emph {et~al.}(2018)\citenamefont
  {Muralidharan}, \citenamefont {Chaudhari}, \citenamefont {Pratt},\ and\
  \citenamefont {Rempe}}]{muralidharan2018sei}%
  \BibitemOpen
  \bibfield  {author} {\bibinfo {author} {\bibfnamefont {A.}~\bibnamefont
  {Muralidharan}}, \bibinfo {author} {\bibfnamefont {M.~I.}\ \bibnamefont
  {Chaudhari}}, \bibinfo {author} {\bibfnamefont {L.~R.}\ \bibnamefont
  {Pratt}},\ and\ \bibinfo {author} {\bibfnamefont {S.~B.}\ \bibnamefont
  {Rempe}},\ }\bibfield  {title} {\bibinfo {title} {Molecular dynamics of
  lithium ion transport in a model solid electrolyte interphase},\ }\href
  {https://doi.org/10.1038/s41598-018-28869-x} {\bibfield  {journal} {\bibinfo
  {journal} {Sci. Rep.}\ }\textbf {\bibinfo {volume} {8}},\ \bibinfo {pages}
  {10736} (\bibinfo {year} {2018})}\BibitemShut {NoStop}%
\bibitem [{\citenamefont {Rusch}\ \emph {et~al.}(2025)\citenamefont {Rusch},
  \citenamefont {Mohebi~Satalsari}, \citenamefont {Zuccolotto-Bernez},
  \citenamefont {Escobedo-S{\'a}nchez},\ and\ \citenamefont
  {Franosch}}]{rusch2025}%
  \BibitemOpen
  \bibfield  {author} {\bibinfo {author} {\bibfnamefont {R.}~\bibnamefont
  {Rusch}}, \bibinfo {author} {\bibfnamefont {Y.}~\bibnamefont
  {Mohebi~Satalsari}}, \bibinfo {author} {\bibfnamefont {A.~B.}\ \bibnamefont
  {Zuccolotto-Bernez}}, \bibinfo {author} {\bibfnamefont {M.~A.}\ \bibnamefont
  {Escobedo-S{\'a}nchez}},\ and\ \bibinfo {author} {\bibfnamefont
  {T.}~\bibnamefont {Franosch}},\ }\bibfield  {title} {\bibinfo {title}
  {Intermediate scattering function of colloids in a periodic laser field},\
  }\href {https://doi.org/10.1039/d5sm00211g} {\bibfield  {journal} {\bibinfo
  {journal} {Soft Matter}\ }\textbf {\bibinfo {volume} {21}},\ \bibinfo {pages}
  {4908} (\bibinfo {year} {2025})}\BibitemShut {NoStop}%
\end{thebibliography}

%

\end{document}